\documentclass[11pt]{article}

\usepackage[margin=1in]{geometry}
\usepackage{amsmath,amssymb,amsthm,mathtools}
\usepackage{booktabs,array,multirow}
\usepackage{enumitem}
\usepackage{hyperref}
\usepackage[T1]{fontenc}
\usepackage[utf8]{inputenc}

\newtheorem{theorem}{Theorem}[section]
\newtheorem{lemma}[theorem]{Lemma}
\newtheorem{proposition}[theorem]{Proposition}
\newtheorem{corollary}[theorem]{Corollary}

\theoremstyle{definition}
\newtheorem{definition}[theorem]{Definition}
\newtheorem{remark}[theorem]{Remark}
\newtheorem{example}[theorem]{Example}
\newtheorem{barrier}[theorem]{Barrier}

\newenvironment{algobox}[1]{%
  \begin{center}
  \begin{minipage}{0.96\textwidth}
  \hrule\vspace{4pt}
  \noindent\textbf{#1}\vspace{4pt}\hrule\vspace{6pt}
}{%
  \vspace{4pt}\hrule
  \end{minipage}
  \end{center}
}

\newcommand{\OPT}{\mathrm{OPT}}

\newcommand{\MSF}{\mathrm{MSF}}
\newcommand{\ST}{\mathrm{ST}}
\newcommand{\poly}{\mathrm{poly}}
\newcommand{\polylog}{\mathrm{polylog}}
\newcommand{\tO}{\widetilde{O}}

\newcommand{\R}{\mathbb{R}}
\newcommand{\Z}{\mathbb{Z}}
\newcommand{\E}{\mathbb{E}}
\newcommand{\one}{\mathbf{1}}
\newcommand{\eps}{\epsilon}
\newcommand{\elln}{\ell}

\title{Fully-Dynamic Directed Steiner Tree and Strongly Connected Steiner Subgraph}

\author{
Bibek Maharjan \qquad Gokarna Sharma\\
\small Kent State University \\ \texttt{\{bmaharj1, gsharma2\}@kent.edu}
}

\date{}

\begin{document}
\maketitle

\begin{abstract}
We study the \emph{fully-dynamic rooted Directed Steiner Tree} (DST) and \emph{Strongly Connected Steiner Subgraph} (SCSS) problems on a fixed nonnegatively weighted digraph $G=(V,E,w)$ under terminal insertions and deletions. Unlike undirected graphs—where $(2+\eps)$-approximation is achievable with sublinear worst-case update time, subquadratic space, and $O_\eps(1)$ worst-case edge recourse—arc asymmetry induces a sharp phase transition: terminal-only solutions suffer an $\Omega(k)$ gap, symmetric distance and spanning-forest primitives fail, and constant recourse forces super-constant competitive ratios even with unbounded computation.

We map the feasibility-versus-impossibility landscape across five regimes:
(1)~\textbf{Weighted two-hop spiders:} Via price-separated online covering and highest-price-first priority refreshes, we achieve deterministic, adaptive, polynomial-time $O(\log^3(2n))$-approximation in $8$ worst-case ($3$ prefix-amortized) physical arc edits for exact-assignment outputs and $6$ worst-case physical arc edits for subgraph outputs ($5$ with free singleton incidences, $4$ with all incidences free), plus $O(f\log(2n))$ worst-case update time for maximum client frequency $f$. We pair this with matching $\Omega(\sqrt{n})$ lower bounds at $\le 5$ exact-assignment and $\le 3$ subgraph worst-case physical arc edits, and tight $n$-independent tradeoffs in peak population $K$.
(2)~\textbf{Unrestricted planar digraphs ($\alpha=\infty$):} Using a binary-interval three-path planar separator hierarchy, replay-free resets, and a rotating stable virtual anchor, we obtain deterministic, adaptive, polynomial-time $O(\log^6(2n))$-approximation in $O(1)$ worst-case metric arc edits ($36$ for a reachability union, $72$ for an out-arborescence, and $O(1)$ for SCSS), alongside $O(\log^2(2K))$ in $O(\log(2K))$ worst-case metric arc edits.
(3)~\textbf{Layered DAGs and general metrics ($\alpha=\infty$):} We obtain deterministic adaptive worst-case recourse via greedy-prefix calendars and decoupled-depth snapshots, as well as oblivious expected $O(\polylog\, n)$ ratios with unconditional $O(L)$ physical / $O(1)$ metric worst-case arc edits, supported by flow-LP and adaptive-rounding barriers.
(4)~\textbf{$\alpha$-Asymmetric digraphs:} Via cyclic Euler-tour loop-token sequences, we lift undirected graph-model guarantees to true out-arborescences (DST) and simple directed cycles (SCSS) of ratio $(1+\alpha)\rho_{\mathrm{und}}$ with zero $\alpha$-dependence in update time, space, or worst-case metric arc edits, and obtain sublinear-in-$\alpha$ ratios ($O(\sqrt{\alpha})$ and polynomial-time $O(\alpha^{2/3})$) on $[1,\alpha]$-range metrics.
(5)~\textbf{Bounded treewidth, materialization, and complexity barriers:} We maintain exact-cost DST in $O(f(\tau)\log n)$ worst-case time for treewidth $\tau$, characterize one-shot physical materialization (linear time on DAGs vs.\ Negative-Triangle hardness for evaluation and literal expansion), and establish tight recourse lower bounds plus SETH and OMv update-time barriers up to $2^{(\log_2 n)^{1-\eta}}$-approximation.
\end{abstract}

\section{Introduction}\label{sec:intro}

Maintaining an approximately optimal Steiner network as terminals join and leave is a central problem in dynamic graph algorithms and online network design. In the undirected setting, the classical minimum spanning tree (MST) heuristic~\cite{KMB81,TM80} bounds the cost of connecting terminals using shortest paths alone within a factor of $2$ of the optimal Steiner tree $\OPT(A)$. Leveraging this terminal-MST ceiling, recent work has resolved the fully-dynamic undirected Steiner tree problem across both the finite metric-space model~\cite{MBSK26metric} and the weighted-graph model~\cite{MBSK26graph}, achieving near-$2$-approximation simultaneously with sublinear worst-case update time, subquadratic or near-linear space, constant worst-case edge recourse, and zero dependence on metric spread.

In real-world routing, multicast, and network-design settings, however, links are inherently asymmetric: link costs, latencies, or reachability in one direction need not match the reverse direction. This motivates the \emph{fully-dynamic rooted Directed Steiner Tree} (DST) problem: given a fixed nonnegatively edge-weighted directed graph $G=(V,E,w)$ on $n=|V|$ vertices and $m=|E|$ arcs with a fixed root $r \in V$, an online adversary inserts and deletes terminals in a live set $A_t \subseteq V \setminus \{r\}$ (of peak size $K = \max_t |A_t|$). After each update, the algorithm must maintain a feasible subgraph (or rooted out-arborescence) $F_t$ reaching every $a \in A_t$ from $r$, minimizing simultaneously:
\begin{enumerate}[leftmargin=1.5em,itemsep=1pt]
  \item \textbf{Current-Cost Competitive Ratio:} $w(F_t) \le \rho \cdot P_r(A_t)$ at every update boundary, where $P_r(A_t)$ is the current optimal DST cost (with zero dependence on metric spread $D$);
  \item \textbf{Recourse (Arc Edits):} the symmetric difference $|F_t \triangle F_{t-1}|$ per update (worst-case or prefix-amortized, measured in physical arcs or directed metric arcs); and
  \item \textbf{Computation Time and Space:} preprocessing time, update/query time, and retained space.
\end{enumerate}
Alongside rooted DST, we study its root-free counterpart, \emph{fully-dynamic Strongly Connected Steiner Subgraph} (SCSS), where the algorithm maintains a strongly connected subgraph spanning $A_t$ against the current optimum $C(A_t)$.

\paragraph{Why Going Directed Is a Phase Transition.}
Moving from undirected to directed graphs breaks every structural pillar of~\cite{MBSK26metric,MBSK26graph}:
\begin{itemize}[leftmargin=1.5em,itemsep=2pt]
  \item \emph{No $O(1)$ offline or terminal-only ceiling:} Offline DST admits $O_\eps(k^\eps)$-approximation in polynomial time~\cite{CCC+99} and $O(\log^2 k/\log\log k)$ in quasipolynomial time~\cite{GLL19}, which is tight under standard complexity assumptions. Moreover, restricting to terminal-only arcs ($V(F_t) = A_t \cup \{r\}$) incurs an $\Omega(k)$ gap even in complete directed metrics (Proposition~\ref{prop:term-only}).
  \item \emph{No $O(1)$ competitive ratio with $O(1)$ recourse:} Even with unbounded computation time and insertions only, $s=O(1)$ arc edits per update forces a worst-prefix ratio of $\Omega_s(K^{1/s})$ (and $\Omega_s((\log^2 n/\log\log n)^{1/d})$ in $n$), ruling out $O(1)$ or $o(\log n)$ competitive ratios.
  \item \emph{Quadratic jump in update-time hardness:} On undirected graphs, OMv rules out $O(n^{1/2-c})$ update time for exact-cost Steiner tree or $<3$-stretch certificates~\cite{MBSK26graph}. On directed depth-$2$ DAGs, OMv already rules out $O(n^{1-c})$ time for $(2-\eps)$-approximate cost, and SETH rules out $O(n^{1-c})$ and $O(m^{1-c})$ time even for $2^{(\log_2 n)^{1-\eta}}$-approximate DST and SCSS cost.
  \item \emph{Collapse of undirected primitives:} Dynamic MSF oracles, symmetric bidirectional ball search, radial-list cut preservation, and Mehlhorn's Voronoi materialization all rely on symmetry $d(u,v)=d(v,u)$. Even when asymmetry $\alpha = \max_{u \neq v} d(u,v)/d(v,u)$ is finite, orienting a dynamically maintained undirected tree away from $r$ can reverse $\Omega(n)$ arcs on a single undirected edge edit.
\end{itemize}

\subsection{Our Contributions}

We resolve the fully-dynamic DST and SCSS landscape across unrestricted digraphs (Table~\ref{tab:master-unrestricted}) and $\alpha$-asymmetric digraphs (Table~\ref{tab:master-asymmetric}), establishing both sharp positive algorithms and matching structural and fine-grained barriers. Formal definitions of all output contracts, recourse models, and algorithmic terms (including exact-assignment vs.\ exact-cost, physical vs.\ metric arc edits, prefix-amortized recourse, free-start initialization, price-separated covering, epoch replay, and oblivious vs.\ adaptive adversaries) are given in Section~\ref{sec:prelim}.

\begin{table}[t]
\centering
\footnotesize
\setlength{\tabcolsep}{3.5pt}
\renewcommand{\arraystretch}{1.18}
\begin{tabular}{@{}llll@{}}
\toprule
\textbf{Regime / Graph Class ($\alpha = \infty$)} & \textbf{Approx.\ Ratio} & \textbf{Arc Edits (Model)} & \textbf{Comp.\ / Adversary} \\
\midrule
Weighted 2-hop spiders (exact-assign.) & $O(\log^3(2n))$ & $8$ WC / $3$ PA (phys.) & Poly, det., adaptive \\
Laminar free-inc.\ spiders (exact-assign.) & $O(\log^2(2n))$ & $8$ WC / $3$ PA (phys.) & Poly, det., adaptive \\
Weighted 2-hop spiders (subgraph) & $O(\log^3(2n))$ & $6$ WC (phys.; $5$/$4$ free) & Poly, det., adaptive \\
Bounded-freq.\ $f$ spiders (exact-assign.) & $O(f\log(2n))$ & $8$ WC (phys.) & $O(f\log(2n))$ WC, det. \\
Spiders, $n$-indep.\ (exact-assign.\ / free sub.) & $O_d(H_K K^{1/d})$ & $3+2d$ / $3+d$ PA (phys.) & Poly, det., adaptive \\
Spiders, $n$-indep.\ WC (exact-assign.) & $K^{1/a}e^{O_a(\sqrt{\ln K\ln\ln K})}$ & $\max(14,4a+2)$ WC (phys.) & Poly, det., adaptive \\
Spiders, free-start del.\ (exact-assign.) & $e^{O(\sqrt{\ln K\ln\ln K})}$ / $e^4 H_K$ & $10$ WC / $8$ PA (phys.) & Poly, det., adaptive \\
Spiders, insertions-only (exact-assign.) & $O(\log^2(2n))$ & $2$ WC (phys.) & Unrestr., det., adaptive \\
\midrule
Planar DST (union / out-tree) & $O(\log^6(2n))$ & $36$ / $72$ WC (metric) & Poly, det., adaptive \\
Planar SCSS (root-free) & $O(\log^6(2n))$ & $O(1)$ WC (metric) & Poly, det., adaptive \\
Planar DST \& SCSS (in $K$) & $O(\log^2(2K))$ & $O(\log(2K))$ WC (metric) & Poly, det., adaptive \\
\midrule
Depth-$L$ DAGs (DST) & $O(4^L\log(2K))$ & $O(L\log(2K))$ WC (phys.) & Poly (fixed $L$), adaptive \\
Depth-$L$ DAGs, path mult.\ $F$ & $O(F\log(2n))$ & $5L$ / $10L$ WC (phys.) & $O(FL\log(2n))$ WC, det. \\
Depth-$L$ DAGs (oblivious) & $O_L(\polylog\, n)$ (exp.) & $5L$ / $10L$ WC (phys.) & Poly (fixed $L$), oblivious \\
General metrics (DST / SCSS) & $O_d(\gamma K^{2/d})$ & $O(cd)$ WC (metric) & Poly (fixed $h,d$), adaptive \\
General metrics (oblivious) & $O(\log^{11}(2n))$ (exp.) & $20/40$ / $O(1)$ WC (metric) & Quasipoly, oblivious \\
\midrule
Bounded treewidth $\tau$ (DST) & Exact-cost ($1$) & Implicit witness & $O(f(\tau)\log n)$ WC, det. \\
\bottomrule
\end{tabular}
\caption{Summary of upper bounds for unrestricted-asymmetry ($\alpha=\infty$) fully-dynamic DST and SCSS. Here $n=|V|$, $K=\max_t |A_t|$, $H_K=\sum_{j=1}^K 1/j$, WC = worst-case, PA = prefix-amortized, ``$5$/$4$ free'' means $5$ WC with free singleton incidences and $4$ WC with all incidences free, and $f(\tau)=2^{O((\tau+1)\log(\tau+2))}$.}
\label{tab:master-unrestricted}
\end{table}

\begin{table}[t]
\centering
\footnotesize
\setlength{\tabcolsep}{3.5pt}
\renewcommand{\arraystretch}{1.18}
\begin{tabular}{@{}llll@{}}
\toprule
\textbf{Regime ($\alpha$-Asymmetric Digraphs)} & \textbf{DST / SCSS Ratio} & \textbf{WC Update Time} & \textbf{Space / WC Metric Edits} \\
\midrule
Dense general & $(1+\alpha)(2+\eps)$ & $\tO(ta\sqrt{n}+E)$ & $O(n^2)$ / $O(s_2)$ \\
Sparse general ($m=\tO(n)$) & $(1+\alpha)(2+\eps)$ & $\tO((4^{B_2}+t)an^{1/2+\sigma})$ & $\tO(n^{2-2\sigma/B_2})$ / $O(s_2)$ \\
Sub-$\sqrt{n}$ radial ($k \ge 2$) & $(1+\alpha)(4k-2)$ & $\tO_k(tn^{1/k})$ & $\tO_k(tn^{1+1/k})$ / $\tO_k(n^{1/k})$ \\
Sub-$\sqrt{n}$ Extension Lock & $(1+\alpha)(8k-4+\eps)$ & $\tO_k(ts_1 n^{1/k})$ & $\tO_k(tn^{1+1/k})$ / $O_k(s_1)$ \\
Planar / $F$-minor-free (sub-$\sqrt{n}$) & $(1+\alpha)(2+\eps)$ & $\tO_{F,\eps}(tn^{1/3})$ & $\tO_{F,\eps}(tn)$ / $\tO_{F,\eps}(n^{1/3})$ \\
Planar / $F$-minor-free (const.\ rec.) & $(1+\alpha)(2+\eps)$ & $\tO_{F,\eps}(t\sqrt{n})$ & $\tO_{F,\eps}(tn)$ / $O(s_2)$ \\
Planar / $F$-minor-free (portal lock) & $(1+\alpha)(4+\eps)/(8+\eps)$ & $\tO_{F,\eps}(t)$ & $\tO_{F,\eps}(tn)$ / $O(P)$ / $O(s_1)$ \\
Doubling dim.\ $d_0$ (mixed) & $(1+\alpha)(2+\eps)$ & $\tO(L_{\mathrm{dbl}}(ts_2+\sqrt{ns_2}))$ & $\tO(tnL_{\mathrm{dbl}})$ / $O(s_2)$ \\
$[1,\alpha]$-range metrics (DST) & $O(\alpha^{2/3})$ / $O(\sqrt{\alpha})$ & Poly / Unrestricted & Poly / $\le 88$ WC \\
\midrule
\multicolumn{4}{@{}p{\textwidth}@{}}{\textbf{Key Lower Bounds \& Fine-Grained Barriers:}} \\
\multicolumn{4}{@{}p{\textwidth}@{}}{$\bullet$ \emph{Spiders WC mixed:} $\Omega(\sqrt{n})$ at $s \le 5$ exact-assign.\ / $s \le 3$ weighted subgraph (vs.\ $O(\log^2 n)$ at $s=2$ insertions).} \\
\multicolumn{4}{@{}p{\textwidth}@{}}{$\bullet$ \emph{Spiders PA / WC insertions:} $\Omega_s((\log^2 n/\log\log n)^{1/d})$ PA; $\Omega_s(\log n)$ WC; exact $\Theta_s(K^{1/d})$ on nested arrivals.} \\
\multicolumn{4}{@{}p{\textwidth}@{}}{$\bullet$ \emph{Metric asymmetry:} $\Omega_s(\min\{\alpha,K,\log^2 n/\log\log n\}^{1/d_0})$; sharp $1+\alpha$ path LB; $\alpha+\frac{1}{1+\alpha}$ tree-route LB.} \\
\multicolumn{4}{@{}p{\textwidth}@{}}{$\bullet$ \emph{SETH / OMv time:} $\Omega(n^{1-o(1)})$ \& $\Omega(m^{1-o(1)})$ for $2^{(\log_2 n)^{1-\eta}}$ DST/SCSS cost; $\Omega(n^{1-o(1)})$ OMv for exact-cost sym.\ SCSS.} \\
\bottomrule
\end{tabular}
\caption{Summary of $\alpha$-asymmetric DST (true out-arborescence) and root-free SCSS (simple directed cycle, capped at $\min\{k,(1+\alpha)\rho\}$) guarantees transferred from~\cite{MBSK26graph}, plus $[1,\alpha]$-range sublinear-in-$\alpha$ bounds and main barriers. Here $a=1/\eps$, $s_1=a\ln(2a)$, $s_2=a^2\ln(2a)$, $B_2=\lceil 2.01a\rceil$, $P=O_F(a\log^2 n)$, $L_{\mathrm{dbl}}=(2a)^{O(d_0)}$, $t=t_{\MSF}$.}
\label{tab:master-asymmetric}
\end{table}

In detail, our contributions span six interconnected fronts:
\begin{enumerate}[leftmargin=1.5em,itemsep=2pt]
  \item \textbf{Price-Separated Online Covering and Sharp Spider Thresholds (Section~\ref{sec:spiders}):} We separate the clients \emph{certifying} a dyadic price $p$ from the clients \emph{using} its cover (at $2p$), and drain expired epochs via a highest-price-first priority queue. This yields $O(\log^3(2n))$ ratio in $8$ WC ($3$ PA) exact-assignment physical arc edits, $6$ WC weighted-subgraph edits ($5$ with free singleton incidences, $4$ all-free), and $O(f\log(2n))$ WC time for frequency-$f$ spiders. Complementing this with $n$-independent density-repair and decoupled-depth snapshot schedules matches the exact PA exponents ($3+2d$ / $3+d$) and cuts the WC exponent to $4/s$.
  \item \textbf{Worst-Case Layered DAGs, General Metrics, and Oblivious Rounding (Section~\ref{sec:layered}):} Using bounded-change tree restrictions ($\lambda=L$ physical, $\lambda=4$ metric), a calendar of greedy prefixes, and deterministic fractional cut replay paired with monotone tree rounding, we achieve worst-case recourse across $L$-layered DAGs and general directed metrics, while proving depth-$4$ physical LP and depth-$2$ adaptive rounding barriers.
  \item \textbf{Polylogarithmic Unrestricted Planar DST and SCSS in Constant WC Edits (Section~\ref{sec:planar}):} Bypassing online copy rounding and ordered replay via a binary-interval three-path planar separator hierarchy and a replay-free reset queue, we achieve deterministic, adaptive, polynomial-time $O(\log^6(2n))$ ratio in $36/72$ WC metric edits (DST) and $O(1)$ WC metric edits (SCSS via a rotating stable virtual anchor).
  \item \textbf{Full $\alpha$-Asymmetric Lift and Sublinear-in-$\alpha$ Metrics (Section~\ref{sec:asymmetry}):} Replacing naive tree orientation (which triggers $\Omega(n)$ reversals) by cyclic Euler-tour loop-token sequences on the underlying undirected graph $H$ lifts every bound of~\cite{MBSK26graph} to true out-arborescences and root-free SCSS cycles with zero $\alpha$-dependence in time, space, or recourse. We also construct a directed sparse landmark oracle, separate directed and undirected doubling dimension, achieve $O(\sqrt{\alpha})$ / $O(\alpha^{2/3})$ on $[1,\alpha]$-range metrics, and prove $1+\alpha$ path, $\alpha+\frac{1}{1+\alpha}$ tree-route branching, and Negative-Triangle roundtrip-bunch barriers.
  \item \textbf{Exact-Cost Bounded-Treewidth DST and One-Shot Physical Materialization (Section~\ref{sec:tw-mat}):} We give an $O(f(\tau)\log n)$ WC-time exact-cost bounded-treewidth DST algorithm (with a Group Steiner barrier) and chart the exact tractability of one-shot physical materialization ($O(m+n)$ on DAGs, SCC-parameterized, symmetric-distance, and FVS-parameterized vs.\ directed Voronoi failure and Negative-Triangle hardness for evaluation/literal expansion).
  \item \textbf{Tight Recourse and Fine-Grained Complexity Barriers (Section~\ref{sec:barriers}):} We establish unconditional recourse lower bounds in both $K$ and $n$ (including the $\Omega(\sqrt{n})$ mixed-vs.-insertions separation at $s \le 5$ exact-assignment / $s \le 3$ subgraph), and fine-grained SETH and OMv update-time barriers up to $2^{(\log_2 n)^{1-\eta}}$-approximation and down to constant $\alpha$ and symmetric SCSS.
\end{enumerate}

\subsection{Related Work}

\paragraph{Offline DST and SCSS.}
Charikar et al.~\cite{CCC+99} gave the classical $O(i^3 k^{1/i})$-approximation for DST in $n^{O(i)}$ time (see Grandoni, Laekhanukit, and Li~\cite{GLL19} for the corrected height-reduction history). Grandoni et al.~\cite{GLL19} achieved randomized $O(\log^2 k/\log\log k)$ in quasipolynomial time $n^{O(\log^5 k)}$, matching their conditional lower bound under the Projection Games Conjecture. On planar digraphs, Friggstad and Mousavi~\cite{FM23} gave polynomial-time $O(\log k)$-approximation, and Chekuri, Jain, Kulkarni, Zheng, and Zhu~\cite{CJK+24} established an $O(\log^2 k)$ cut-LP gap, an $O(\log k)$ minimum-density planar DST algorithm, and a three-path shortest-path separator. For bounded depth $L$, Rothvo\ss~\cite{Rot11} gave an $O(L\log k)$ Lasserre-hierarchy gap, while Li and Laekhanukit~\cite{LL22} proved polynomial integrality gaps for physical flow LPs. For a constant number of terminals, Feldman and Ruhl~\cite{FR06} gave exact polynomial-time algorithms for Directed Steiner Network and SCSS.

\paragraph{Online and Dynamic Steiner Trees.}
For undirected dynamic Steiner trees, Imase and Waxman~\cite{IW91} proved a tight $\Theta(\log k)$ no-recourse bound; Megow et al.~\cite{MSVW12}, Gu, Gupta, and Kumar~\cite{GGK16}, and Gupta and Kumar~\cite{GK14} developed recourse algorithms, culminating in~\cite{MBSK26metric} ($(2+\eps)$ in $O(\eps^{-2}\ln(2/\eps))$ WC edits) and~\cite{MBSK26graph} (combining $(2+\eps)$ and $O_\eps(1)$ WC recourse with sublinear worst-case update time and subquadratic/near-linear space across general, sparse, planar/$F$-minor-free, and doubling graphs, improving~\cite{LOPSZ15,GHMY26}). For directed graphs without recourse, Westbrook and Yan~\cite{WY95} proved a tight deterministic $\Theta(k)$ bound, and Chakrabarty, Ene, Krishnaswamy, and Panigrahi~\cite{CEKP15} gave $O(k^\eps\polylog\, n)$ (poly-time) and $\polylog\, n$ (quasipoly-time) randomized bounds for oblivious online buy-at-bulk. Alon et al.~\cite{AAABN06,AAABN09} pioneered online fractional Set Cover and Group Steiner Tree. For dynamic Set Cover (which corresponds to open-set maintenance on two-hop spiders without client-assignment recourse), Abboud et al.~\cite{AAGPS19} proved SETH update-time lower bounds and recent work studied worst-case set recourse~\cite{BHI18,PS26}. Prior to this work, no fully-dynamic rooted DST or SCSS algorithm with sublinear-in-$k$ ratio and bounded recourse or sublinear update time was known.

\paragraph{Fine-Grained Complexity.}
Our conditional time barriers reduce from the Online Matrix-Vector Multiplication (OMv) conjecture~\cite{HKNS15}, the Strong Exponential Time Hypothesis (SETH) via the Impagliazzo--Paturi--Zane sparsification lemma~\cite{IPZ01} and asymmetric gap-containment~\cite{AAGPS19}, the Negative-Triangle / APSP conjecture~\cite{VW18}, and Group Steiner hardness~\cite{HK03}.

\section{Model, Output Contracts, and Terminology}\label{sec:prelim}

\subsection{Graphs, Objectives, and Update Regimes}

Let $G=(V,E,w)$ be a fixed directed graph with $n=|V|\ge 2$ vertices, $m=|E|$ arcs, and nonnegative rational arc weights $w: E \to \R_{\ge 0}$. Let $d_G(u,v) \in \R_{\ge 0} \cup \{\infty\}$ denote the shortest directed path length from $u$ to $v$ in $G$, and let $\Delta(u,v) := d_G(u,v) + d_G(v,u)$ denote the roundtrip distance. For a fixed root $r \in V$ and live terminal set $A_t \subseteq V \setminus \{r\}$ (with $k_t = |A_t|$ and peak population bound $K = \max_t k_t \ge 1$):
\begin{itemize}[leftmargin=1.5em,itemsep=2pt]
  \item \textbf{Rooted Directed Steiner Tree (DST):} Every $a \in A_t$ is assumed reachable from $r$ (or infeasibility is reported). The optimal cost is
  \[
    P_r(A_t) := \min\bigl\{ w(F) : F \subseteq E,\; \forall a \in A_t,\; r \leadsto_F a \bigr\}, \qquad w(F) = \sum_{e \in F} w(e).
  \]
  We write $\delta_x := d_G(r,x) = P_r(\{x\})$ for the singleton distance.
  \item \textbf{Strongly Connected Steiner Subgraph (SCSS):} Every live set $A_t$ lies inside a single strongly connected component of $G$. The optimal cost is
  \[
    C(A_t) := \min\bigl\{ w(F) : F \subseteq E,\; F \text{ is strongly connected and } A_t \subseteq V(F) \bigr\},
  \]
  with $C(\emptyset) = C(\{x\}) = 0$.
\end{itemize}
Each update inserts one absent terminal into $A_t$ or deletes one present terminal from $A_t$ (in the bursty model, a burst of $r \le b$ updates is applied before publication). Reinsertions are treated as fresh terminal lifetimes.

\subsection{Output Contracts, Recourse Models, and Algorithmic Terminology}\label{sec:terminology}

To avoid ambiguity across graph models and proof techniques, we standardize all output, recourse, adversary, and scheduling terms used throughout the paper.

\begin{definition}[Output Contracts and Disambiguation of ``Exact'']\label{def:contracts}
At each update boundary $t$, an algorithm publishes an arc set $F_t$ (optionally using non-terminal Steiner vertices). We distinguish the arc domain and the structural form of $F_t$:
\begin{enumerate}[leftmargin=1.5em,itemsep=2pt]
  \item \textbf{Physical vs.\ Metric Arcs:} A \emph{physical} output uses only arcs from the input arc set $E$. A \emph{metric} output uses finite-distance ordered pairs $(u,v) \in V \times V$ of weight $d_G(u,v)$. Expanding metric arcs along shortest paths and extracting a discovery tree (or restricting to the strong component) shows that physical and metric optima coincide for both DST and SCSS.
  \item \textbf{Subgraph vs.\ Out-Arborescence vs.\ Exact-Assignment Output:}
  \begin{itemize}[leftmargin=1.2em,itemsep=1pt]
    \item A \emph{subgraph output} need only satisfy reachability from $r$ (DST) or strong connectivity (SCSS) and is permitted to retain unused branches or disconnected arcs.
    \item An \emph{out-arborescence (out-tree) output} is a directed tree rooted at $r$ with in-degree $1$ at every non-root vertex in $V(F_t)$.
    \item On two-hop spiders (Section~\ref{sec:spiders}), an \emph{exact-assignment output} publishes precisely one allowed incidence arc $hx$ per live client $x \in A_t$ and precisely the root-to-hub opening arcs $rh$ used by those live incidences (no unused openings and no stale or disconnected incidences).
  \end{itemize}
  \item \textbf{Exact-Assignment vs.\ Exact-Cost:} Throughout the paper, \emph{exact-assignment} refers strictly to the tight spider output format above, whereas \emph{exact-cost} (or \emph{exact optimal cost}) refers to approximation ratio $\rho = 1$ (e.g., maintaining $P_r(A_t)$ or $C(A_t)$ without approximation error, as in Section~\ref{sec:tw-mat} and Theorem~\ref{thm:omv-barriers}).
\end{enumerate}
\end{definition}

\begin{definition}[Competitive Ratio, Recourse, and Initialization]\label{def:recourse}
Let $F_t$ be the published arc set after update $t$.
\begin{enumerate}[leftmargin=1.5em,itemsep=2pt]
  \item \textbf{Current-Cost Competitiveness:} An algorithm is $\rho$-competitive if $w(F_t) \le \rho \cdot P_r(A_t)$ (resp.\ $\rho \cdot C(A_t)$) at every boundary $t$, including $w(F_t) = 0$ whenever the current optimum is $0$.
  \item \textbf{Recourse (Arc Edits):} The \emph{recourse} at update $t$ is the symmetric difference $e_t := |F_t \triangle F_{t-1}|$, counting both arc additions and arc removals (including zero-weight arcs; reversing an arc costs $2$). We refer to $e_t$ as \emph{physical arc edits} in the physical model and \emph{metric arc edits} in the metric model (and specify \emph{exact-assignment physical arc edits} or \emph{subgraph physical arc edits} when comparing output formats on spiders).
  \item \textbf{Worst-Case (WC) vs.\ Prefix-Amortized (PA) Recourse:} An algorithm has \emph{worst-case (WC) recourse} $s$ if $e_t \le s$ for every update $t \ge 1$. It has \emph{prefix-amortized (PA) recourse} $s$ if, starting from the empty state ($A_0 = \emptyset$, $F_0 = \emptyset$) with no initial credit, every finite prefix of $T \ge 1$ updates satisfies $\sum_{t=1}^T e_t \le sT$. Unlike standard asymptotic amortization, prefix-amortized recourse forbids borrowing credit from future updates or hiding initialization work.
  \item \textbf{Empty Start vs.\ Free-Start Initialization:} In mixed-update and insertions-only regimes, algorithms begin from the \emph{empty start} ($A_0 = \emptyset, F_0 = \emptyset$). In deletions-only regimes, \emph{free-start initialization} allows the algorithm to choose its initial feasible solution $F_0$ on the initial terminal set $A_0$ (for example, by privately simulating insertions of $A_0$ before any deletion occurs), in contrast to a \emph{prescribed initial optimum} where an adversary fixes $F_0$ to an arbitrary optimal solution.
\end{enumerate}
\end{definition}

\begin{definition}[Adversaries and Covering / Scheduling Terminology]\label{def:terms}
We use the following standardized terminology across Sections~\ref{sec:spiders}--\ref{sec:barriers}:
\begin{enumerate}[leftmargin=1.5em,itemsep=2pt]
  \item \textbf{Adaptive vs.\ Oblivious Adversary:} An \emph{adaptive adversary} chooses each update with full knowledge of all prior published outputs $F_1, \dots, F_{t-1}$. An \emph{oblivious adversary} fixes the entire update sequence in advance, independent of any internal random coins of the algorithm. Unless explicitly labeled \emph{oblivious} (Theorem~\ref{thm:oblivious-polylog}), every algorithm in this paper is deterministic and works against an adaptive adversary.
  \item \textbf{Dyadic Scales / Prices:} Values of the form $2^j$ ($j \in \Z$) used to geometrically bucket costs and client singleton distances.
  \item \textbf{Internal Purchases and Epochs:} Our dynamic covering algorithms maintain internal candidate structures that select (\emph{purchase}) stars, paths, or arcs monotonically over a time interval called an \emph{epoch}. An internal purchase incurs no recourse until its arcs are actually published in $F_t$.
  \item \textbf{Price-Separated Online Covering:} A multiscale covering architecture in which clients assigned to dyadic price $z$ \emph{certify} the dual lower bound at price $z$ (entering the admission set $S_z$), while their published service uses internal proposals purchased by the covering structure at the next higher dyadic price $2z$. Decoupling the certifying set from the served set prevents deletion cascades from collapsing the dual certificate.
  \item \textbf{Epoch Replay vs.\ Replay-Free Resets, and Frozen Assignments:} When an epoch's admission counter exceeds a threshold relative to its live population, the epoch \emph{expires} and is reset. Under \emph{epoch replay} (Sections~\ref{sec:spiders} and~\ref{sec:layered}), the fresh epoch is rebuilt by re-inserting all currently surviving members of $S_p$ in their original admission order, preserving prefix invariants. Under a \emph{replay-free reset} (Section~\ref{sec:planar}), the expired epoch is discarded to an empty state without replay, and its users are marked pending for fresh re-insertion from scratch. In both cases, while a pending client awaits its scheduled refresh, its published arcs from the expired epoch remain \emph{frozen} (kept valid and unchanged until the client is refreshed or deleted).
\end{enumerate}
\end{definition}

\begin{remark}[Why Physical Recourse Requires Bounded Depth]\label{rem:phys-hop}
In an unrestricted physical graph, toggling the far endpoint of a directed unit path of length $L > s$ from $r$ (or toggling a second terminal on a directed cycle for SCSS) forces $L$ physical arc edits per update, ruling out any constant physical recourse regardless of symmetry or planarity. Accordingly, physical-arc recourse is studied on bounded-depth ($L$-layered) DAGs and two-hop spiders, while general and planar digraphs use directed metric-arc recourse (the exact directed analog of~\cite{MBSK26graph}).
\end{remark}

\subsection{Asymmetry, Modular Dynamic MSF, and Global Notation}

When $G$ is strongly connected with positive distances between distinct vertices, its \emph{asymmetry} is
\[
  \alpha := \max_{u \neq v \in V} \frac{d_G(u,v)}{d_G(v,u)} \in [1,\infty).
\]
In Section~\ref{sec:asymmetry}, we parameterize undirected dynamic Minimum Spanning Forest (MSF) maintenance by the modular comparison-based oracle interface of~\cite{MBSK26graph}, with effective per-edge update time $t = t_{\MSF}$: $t = \tO(1)$ deterministic amortized~\cite{HdLT01} or randomized adaptive worst-case~\cite{MPGY26}, and $t = n^{o(1)}$ strictly deterministic worst-case~\cite{CGL+20,NSW17}.

\paragraph{Global Notation.}
Throughout the paper, $\elln := \lceil \log_2(2n) \rceil$, $H_j := \sum_{i=1}^j 1/i$ (with $H_0 = 0$), and $[v]_+ := \max(v,0)$. For undirected parameters inherited from~\cite{MBSK26graph}, we write $a = 1/\eps > 1$, $s_1 = a\ln(2a)$, $s_2 = a^2\ln(2a)$, $B_2 = \lceil 2.01a \rceil$, $P = O_F(a\log^2(2n))$ for $F$-minor-free portal degree, $L_{\mathrm{dbl}} = (2a)^{O(d_0)}$ for doubling dimension $d_0$, and $E = ng^2 \cdot \one_{\{1/u \ge \sqrt{n}/g^2\}}$ ($u=\eps/10^5$, $g=t\log^{O(1)} n$) for the strict $O(n^2)$-space switch term. Every bound in this paper is completely independent of the metric spread $D$.

\begin{proposition}[Terminal-Only Gap]\label{prop:term-only}
Even in a complete directed metric, any terminal-only out-arborescence ($V(F_t) = A_t \cup \{r\}$) can have cost arbitrarily close to $k \cdot P_r(A_t)$.
\end{proposition}
\begin{proof}
Take $r \to h$ of cost $1$ and $h \to a_i$ of cost $\delta \in (0,1)$ for $k$ terminals $a_1,\dots,a_k$, completing all other arcs at cost $M > 10k$ and taking shortest-path closure. Every terminal-only incoming arc into $a_i$ costs at least $1+\delta$ (attained from $r$), so any terminal-only arborescence costs at least $k(1+\delta)$, whereas routing through the Steiner hub $h$ costs $1+k\delta$. As $\delta \to 0$, the ratio approaches $k$.
\end{proof}

\section{Weighted Two-Hop Spiders: Constant Worst-Case Recourse and Tight Tradeoffs}\label{sec:spiders}

A \emph{weighted two-hop spider} has root $r$, a set of hubs $h$ with opening arcs $rh$ of cost $w_h \ge 0$, and allowed incidence arcs $hx$ of cost $a_{hx} \ge 0$ to clients $x$. Only clients toggle, all requested clients are reachable, and $\delta_x := P_r(\{x\}) = \min_{h: hx \text{ allowed}}(w_h + a_{hx})$. Clients with $\delta_x = 0$ are served permanently by a fixed zero-cost path while live and excluded from all positive-price structures.

\subsection{Price-Separated Online Covering and Constant Worst-Case Recourse}

To decouple hub openings from client migrations under deletions, we separate the clients \emph{certifying} a dyadic price $p$ from the clients \emph{using} its cover (at price $p/2$), and drain expired epochs via a highest-price-first priority queue.

\begin{lemma}[Online Covering at One Price]\label{lem:spider-cover}
Fix a dyadic price $p > 0$ and define eligible stars
\[
  E_h := \{x : \delta_x \ge p,\; a_{hx} \le p/2,\; hx \text{ allowed}\}, \qquad p/2 \le w_h \le np,
\]
omitting empty stars. Let $S_p$ be the active members at price $p$, $N_p = |S_p|$, and $c_h = |S_p \cap E_h|$. Suppose an epoch begins empty, replays $S_p$ in admission order on reset, allows arbitrary departures, and admits a fresh member only when uncovered by the maintained monotone set of purchased stars. Over any epoch of $B \le 70n$ replay and admission operations, there is a deterministic polynomial-time algorithm maintaining purchased stars of total opening cost at most $D p B$, where $J = \lceil \log_2(4n^3) \rceil$ and $D = 1 + 128\elln J = O(\elln^2)$ (and $D = \elln + 3 = O(\elln)$ when incidences are free and laminar). Moreover, at every boundary,
\begin{equation}\label{eq:price-cert}
  \sum_p p N_p = O(\elln)\, P_r(A).
\end{equation}
\end{lemma}

\begin{proof}
Set $m_h := \lceil w_h/p \rceil + J$. Let $I:[0,J]\to[1,2^J]$ be the piecewise-linear function interpolating $2^u$ at integer $u \in \{0,\dots,J\}$; then $I$ is strictly increasing with $I'(u) \le 2I(u)$ and $I(u+1) \le 2I(u)$. Define
\[
  g_h(c) := \frac{I(Jc/m_h) - 1}{2^J - 1} \in [0,1] \qquad (0 \le c \le m_h),
\]
and maintain $x_h$ equal to the maximum value of $g_h(c_h)$ attained so far in the epoch (initially $0$). We maintain the \emph{ordered-replay invariant}: in the live admission order of $S_p$, every member $x$ has $\sum_{h : x \in E_h} g_h(c_h^{\mathrm{pre}}(x)) < 1$, where $c_h^{\mathrm{pre}}(x)$ is the count of $E_h$ in $x$'s strict prefix. This invariant holds initially and is hereditary under departures (which only decrease prefix counts), so ordered replay preserves it and ensures $c_h \le m_h$ (as $g_h(m_h) = 1$). Since $J/m_h \le 1$, incrementing $c_h$ by $1$ raises $I$ by at most a factor of $2$, so integrating the slope gives
\[
  \sum_{h : x \in E_h} w_h \Delta x_h \le 4Jp \sum_{h : x \in E_h} \bigl(g_h(c_h^{\mathrm{old}}) + (2^J - 1)^{-1}\bigr) \le 8Jp.
\]
For deterministic rounding, initialize $Q_x = 1$ for all clients and $F = 0$ (purchased cost divided by $p$). On each positive increment $u = \Delta x_h$ of an unbought star $h$, perform $k = 16\elln$ sequential trials: in each trial, multiply $Q_x$ by $1+u$ for all currently uncovered $x \in E_h$, and choose the cheaper outcome of buying $h$ (removing covered $Q_x$ and adding $w_h/p$ to $F$) versus skipping $h$ to minimize $F + \frac{1}{n}\sum_{x\text{ uncovered}} Q_x$. Comparing against a randomized decision that buys $h$ with probability $u$ shows that each trial increases the potential by at most $u w_h/p$, since $(1-u)(1+u) \le 1$. Thus throughout the epoch,
\[
  F + \frac{1}{n}\sum_{x\text{ uncovered}} Q_x \le 1 + 8kJB \le 1 + 128\elln J B.
\]
If any uncovered client had $\sum_{h: x \in E_h} x_h \ge 1$, then $1+u \ge 2^u$ on $[0,1]$ would yield $Q_x/n \ge 2^{16\elln}/n > 1 + 128\elln J(70n)$ for $n \ge 2$, a contradiction. Hence every newly admitted uncovered client satisfies the prefix invariant, closing the induction and proving opening cost $\le DpB$.

For \eqref{eq:price-cert}, fix an optimal assignment. Charge any $x \in S_p$ whose optimal incidence satisfies $a_{hx} > p/2$ to $2a_{hx}$. Otherwise $w_h \ge p/2$ (as $\delta_x \ge p$). For each optimal hub $h$, prices $p < w_h/n$ contribute at most $w_h$ across all clients of $h$. The remaining $O(\elln)$ dyadic prices $p \in [w_h/n, 2w_h]$ each satisfy $p|S_p \cap E_h| \le pm_h \le w_h + (J+1)p$; summing $w_h$ over $O(\elln)$ scales and $(J+1)p$ geometrically gives $O(\elln w_h)$.

In the laminar free-incidence case, group eligible stars at price $p$ into dyadic opening bins $[v,2v)$ and retain only inclusion-maximal stars per bin (breaking ties arbitrarily). Retained stars in each bin are pairwise disjoint (laminarity is preserved by filtering $\delta_x \ge p$). Buy a retained star when $c_h$ reaches $\lceil w_h/p \rceil$; each bin pays at most $pB$, giving $D = \elln + 3$, and every discarded optimal star is contained in a kept star of at most twice its cost, preserving \eqref{eq:price-cert}.
\end{proof}

\begin{algobox}{Algorithm 1: Price-Separated Priority Refresh for Weighted Spiders}
\textbf{State:} For each dyadic $z$, maintain the Lemma~\ref{lem:spider-cover} cover at price $2z$ (indexed by $z$) with counter $B_z$ counting its replays and admissions. Declare a singleton or proposal with $w_h \le T D z$ ($T = 65536$) \emph{independent} (kept until deletion; replaced by a cheapest singleton of cost $\le (TD+2)z$ in the subgraph variants).
\begin{enumerate}[leftmargin=1.5em,itemsep=2pt]
  \item \textbf{Insert $x$:} Descend dyadically from the largest $u \le \delta_x$ while covered. Stop at the first uncovered $z$, admit $x$ to $S_z$, and assign $x$ to the last successful proposal at $2z$ (or a cheapest singleton if none).
  \item \textbf{Refresh $x$ (at old price $z$):} Run the same descent using pre-operation structures, stopping no lower than $z$ even if covered there. If staying at $z$, keep $x$'s membership unchanged and adopt the new proposal; if increasing to $z' > z$, move $x$ from $S_z$ to $S_{z'}$ and admit at $z'$.
  \item \textbf{Delete $x$:} Remove $x$ from its $S_z$, cancel any pending refresh task, and drop its published incidence (and independent opening if unused).
  \item \textbf{Expiration (after each elementary operation or refresh):} Whenever $B_z > 64 N_z + 4 N_{2z}$, freeze all dependent price-$z$ users of the expiring epoch as refresh tasks at priority $z$, replay $S_{2z}$ in admission order, and set $B_z \leftarrow N_{2z}$.
  \item \textbf{Service:} Execute pending tasks in descending order of priority $z$ according to the output budget (Theorem~\ref{thm:spider-const-wc}).
\end{enumerate}
\end{algobox}

\begin{lemma}[Suffix Cascade Accounting]\label{lem:suffix-acct}
Fix a dyadic threshold $q$ and consider an interval starting at the last update boundary with no pending work at priorities $z \ge q$ and ending at a boundary with pending work at priorities $\ge q$. Let $U_0, U$ be the initial and final populations at prices $\ge q$, $I$ the entries into prices $\ge q$ (including promotions from below), $X = U_0 + I$, $H$ the sum of expired counters at indices $z \ge q$, $G$ the suffix refresh tasks generated, $M$ the suffix refreshes executed, and $R$ the suffix replay units. Then
\begin{equation}\label{eq:suffix-bound}
  64 G + 4 R \le H, \qquad H \le 68 U_0 + I + M + R, \qquad G \le \frac{17}{15} X.
\end{equation}
Moreover, once the suffix queue empties during service, no lower-priority refresh can trigger a suffix expiration before the next external update.
\end{lemma}

\begin{proof}
At the start of the interval, suffix counters sum to at most $\sum_{z \ge q}(64 N_z + 4 N_{2z}) \le 68 U_0$. Every new admission counted in a suffix counter enters at price $2z \ge 2q$, coming either from an outside entry ($I$) or a suffix refresh ($M$). Each expiration at $z \ge q$ generates at most $N_z$ tasks and replays $N_{2z}$ members against counter $B_z > 64 N_z + 4 N_{2z}$, giving $64 G + 4 R \le H \le 68 U_0 + I + G + R$ (since $M \le G$), whence $63 G + 3 R \le 68 U_0 + I$ and $G \le \frac{17}{15} X$. Finally, a lower-priority refresh promoting a client from $< q$ to $p \ge 2q$ increments $B_{p/2}$ by $1$ while increasing its threshold $64 N_{p/2} + 4 N_p$ by at least $4$ (and decreasing no suffix threshold), so it cannot trigger a suffix expiration.
\end{proof}

\begin{theorem}[Constant Worst-Case and Prefix-Amortized Spider Recourse]\label{thm:spider-const-wc}
On weighted two-hop spiders, Algorithm~1 runs deterministically in polynomial time against an adaptive adversary (including free-start deletions) and achieves approximation ratio $O(\elln^3)$ (and $O(\elln^2)$ on laminar free-incidence spiders) with the following physical arc edit budgets:
\begin{enumerate}[leftmargin=1.5em,itemsep=1pt]
  \item \textbf{Prefix-Amortized (Exact Assignments):} At most $3$ PA edits per update (specifically $(2 + 1/3)T$ over $T$ updates, using reset threshold $16 N_z + 4 N_{2z}$ and draining all jobs after each update).
  \item \textbf{Worst-Case (Exact Assignments):} At most \textbf{$8$ WC edits} per update.
  \item \textbf{Worst-Case (Subgraphs):} At most \textbf{$6$ WC edits} for arbitrary weighted spiders, \textbf{$5$ WC edits} if each client has a cheapest singleton with free incidence, and \textbf{$4$ WC edits} if all incidences are free.
\end{enumerate}
\end{theorem}

\begin{proof}
\emph{Part (1) (PA Exact):} With threshold $16 N_z + 4 N_{2z}$, over any $T$ updates we have $16G + 4R \le H \le T + G + R \le T + H/4$, so $M = G \le H/16 \le T/12$. Each update costs $\le 2$ edits and each refresh $\le 4$ edits, totaling $(2 + 4/12)T = (2 + 1/3)T$. At rest, $\sum_z z B_z \le 18 \sum_z z N_z$, and Lemmas~\ref{lem:spider-cover} and~\ref{lem:suffix-acct} yield $O(D\elln)$ ratio.

\emph{Part (2) (8 WC Exact):} Keep ordinary live references with no garbage or preopening. Reserve $6$ edits for service after the $\le 2$ external edits. Always serve a live task deferred from the previous update first, then highest-price tasks; attempt up to $2$ tasks, deferring the second to the next update if the sum of their actual physical edit costs exceeds $6$. A refresh costs at most $3$ unless it closes its old opening (cost $4$). Because every dependent hub has $w_h > T D z$, each expired epoch of counter $B$ has at most $2DzB/(TDz) = 2B/T$ distinct dependent openings; at most one execution and one deferred preview per epoch-opening pair can witness a last closure. In a busy suffix (Lemma~\ref{lem:suffix-acct}) of $t$ updates, ignore the first update (which may carry a lower deferral); every later update either executes $2$ suffix tasks or witnesses a closing/previewed-closing event, giving
\[
  2t \le G + \frac{4H}{T} + 2 \le 0.58 X \cdot 2 + 2 \implies t \le 0.58 X + 1.
\]
Since a busy suffix has $U \ge 1$ and $U \ge X - t$, we get $H = O(U)$. Letting $b_z$ sum the counters of still-used expired epochs at $z$, summing $\sum_{z \ge q} b_z = O(\sum_{z \ge q} N_z)$ with dyadic weights $q$ yields $\sum_z z b_z = O(\sum_z z N_z)$. Charging current and expired dependent epochs once each, independent paths at $(TD+2)z$ per user, and incidences at $\le z$ yields ratio $O(D\elln)$ via~\eqref{eq:price-cert}.

\emph{Part (3) (6, 5, and 4 WC Subgraphs):} Hold an epoch reference on each dependent hub from first use until expiration, issuing a $1$-edit \emph{release job} at the epoch price when its last epoch user departs (or at expiration if unused). On a refresh, move the old dependent incidence to a $1$-edit \emph{garbage job} at the old price (discarding garbage immediately for free incidences, which remain forever). For the $5$- and $4$-edit variants, preinstall each client's fixed free cheapest-singleton incidence on insertion ($\le 1$ extra edit) and run service only on deletions; for $6$ edits, run service on every update. Reserve $4, 3, 2$ service slots respectively (breaking price ties in favor of refreshes). In the $6$-edit variant, issue a logical $1$-slot job even for free old incidences, charge $2$ slots per refresh and $1$ per unit job, and if $1$ slot remains and a refresh is blocked, execute any highest-price $1$-slot job. In the $5$- and $4$-edit variants, charge $1$ base slot per refresh plus $1$ if it creates a first dependent epoch reference (if $1$ slot remains and a refresh needs $2$, preopen the proposed dependent hub alone and recompute the refresh later).

In a Lemma~\ref{lem:suffix-acct} interval, suffix release jobs satisfy $E \le 2H/T$ and first dependent epoch references satisfy $F \le (2/T)(68U_0 + I + M + R)$, so $E, F \le X/300$. Letting $d$ count deletions in the interval:
\begin{itemize}[leftmargin=1.5em,itemsep=1pt]
  \item \emph{$5$ edits:} $3d \le 2G + E + F \implies d \le 0.77 X$.
  \item \emph{$4$ edits (all incidences free):} no garbage jobs, so $2d \le G + E + F \implies d \le 0.58 X$.
  \item \emph{$6$ edits:} at most one spare slot is lost per step. Three preceding unit jobs charge a lost slot to $1/3$ of their count; a unit preceding a refresh yields a suffix unit for the spare slot; and a refresh preceding a unit can lose a slot only if it was the last pending user of its source epoch (at most $2H/T$ such events). Hence $4t \le 2G + \frac{4}{3}(G+E) + 2H/T$, giving $t \le 0.96 X$.
\end{itemize}
In all three cases $U \ge X - d \ge 0.04 X$ (resp.\ $X - t$), proving $H + G = O(U)$ and ratio $O(D\elln)$ by dyadic summation as in Part~(2).
\end{proof}

\begin{barrier}[Why Algorithm~1 Cannot Drop to $6$ or $7$ Exact-Assignment Physical Arc Edits]\label{bar:spider-67}
For the priority refresh rule of Algorithm~1 with exact-assignment output, $s \in \{6,7\}$ WC edits forces ratio $\Omega(n^{1/4})$ even with previews combining consecutive refreshes. On $N = W^4$ clients with common opening $W$ (incidence $3/8$) and private unit openings (free incidences), inserting clients forces $b \in [W/D, W+J]$ private admissions before the common hub is bought at $p=1$; inserting $a = \lceil b/16\rceil + 2$ common users at $z=1/2$, deleting all $b$ private clients, and deleting common users down to $\lceil b/16\rceil - 1$ triggers an expiration with empty replay. Deleting each newly privatized client keeps at most $2$ live price-$1$ clients (so the common hub is never rebought), while two simultaneous privatizations plus a private deletion require $2 + 6 = 8$ edits. Thus source sparsity ($2B/T$ hubs) does not imply destination sparsity when $\Theta(B)$ clients must move to distinct singletons, leaving a common user at population $3$ for ratio $\ge W/3$.
\end{barrier}

\subsection{Fast Bounded-Frequency Updates}

\begin{theorem}[Sublinear / Polylogarithmic Time for Bounded Frequency]\label{thm:spider-freq}
On weighted two-hop spiders where every client is incident to at most $f \ge 1$ hubs, there is a deterministic adaptive algorithm achieving $O(f\elln)$-approximation, $8$ worst-case physical edits, and $O(f\elln)$ worst-case update operations after polynomial preprocessing, using $O((n+m)\elln)$ space.
\end{theorem}

\begin{proof}
At each dyadic price $p$, buy an eligible star $h$ as soon as $c_h$ reaches $\lceil w_h/p \rceil$ (including on replay). Because fresh admissions must be uncovered, no count overflows, and each admission or replay increments at most $f$ counts, so first purchases cost at most $fpB$ (giving $D = f$ and~\eqref{eq:price-cert} with $J=0$). Apply Theorem~\ref{thm:spider-const-wc}(2).

To avoid scanning neighborhoods during replay, maintain exact global counts $c_h$ independent of epochs. On expiration, simply allocate a fresh epoch ID. Whenever a star $h$ is first touched in a new epoch (prior to any count change or lookup), lazily initialize its \texttt{bought} flag to $\one\{c_h \ge \lceil w_h/p \rceil\}$, which simulates ordered replay exactly since replay counts increase monotonically to the current $c_h$. Precompute each client's $O(\elln)$ relevant prices and eligible incidence lists. Maintain doubly linked lists of dependent users per current epoch so expiration splices the entire list onto the pending list of priority $z$ in $O(1)$ time, and maintain nonempty pending priorities in a balanced binary search tree. Each external update or refresh touches $O(\elln)$ prices and $O(f)$ stars per price, costing $O(f\elln)$ worst-case operations.
\end{proof}

\subsection{Population-Dependent ($n$-Independent) Frontiers and Free-Start Deletions}

When $n$ is huge relative to the peak live population $K$, we obtain $n$-independent tradeoffs in $K$ matching the exact prefix-amortized lower-bound exponents of Section~\ref{sec:barriers}.

\begin{theorem}[Tight PA Exponents in $K$]\label{thm:spider-pa-K}
For any integer $d \ge 1$, there is a deterministic adaptive polynomial-time algorithm on weighted spiders achieving competitive ratio $e^{10d} H_K K^{1/d} = O_d(H_K K^{1/d})$ with at most $3 + 2d$ prefix-amortized physical edits for exact assignments, and at most $3 + d$ PA edits for free-incidence subgraphs.
\end{theorem}

\begin{proof}
Maintain logical stars of birth cost $W_G > 0$ and current price $p_x = W_G / m_G$ for their $m_G$ remaining members (zero-singleton clients separate). Insertions create cheapest singleton stars; deletions drop memberships and discard empty stars. Set $L = \ln K$ and $B = e^{10d} K^{1/d}$. After each update, scan distinct positive prices $z$ in decreasing order: on $\{x : p_x \ge z\}$, find a minimum-density star (by sorting each hub's allowed incidences and testing all prefixes). If its density $q < z/B$, move its members into a fresh star and restart. Publish the live assignment (in the free-incidence subgraph variant, retain all previously published incidences forever and maintain only used openings).

At a stopping state, testing the top $j$ prices gives $p_{(j)} \le B P_r(A)/j$, proving ratio $B H_K$. Over $I$ insertions, $Z$ deletions, and $M$ moved memberships, the nonnegative potential $\Phi = \sum_{x \in A^+} \ln(K p_x / \delta_x)$ rises by $\le L$ per insertion, rises by $\le (m-j)\ln(m/(m-j)) \le j$ on survivors when $j$ of $m$ members leave, and drops by $> \ln B$ per mover, giving
\[
  (\ln B - 1) M \le I L + Z.
\]
To bound opening edits sharply, set $t = \lceil L \rceil + 1$ and let $G$ count repair stars and $U$ count memberships moved into stars of size $< t$, so $G \le M/t + U$. The secondary potential $\Psi = \sum_{x \in A^+} [\ln(p_x/\delta_x)]_+$ starts at $0$, is unchanged by insertions, rises by $\le Z + M$ on survivors, and drops by $> \ln(B/t)$ for every move into a small star (since $q \le \delta_x \le tq$). Thus $U \ln(B/t) \le Z + M$. With $J := \ln(B/t) \ge 8d + L/(2d)$ and $\lambda = 2$ (exact) or $1$ (free-incidence subgraph), total opening edits are $\le 2(I+G)$ and incidence edits $\le I + Z + \lambda M$, yielding
\[
  E \le 3I + \Bigl(1 + \frac{2}{J}\Bigr) Z + \Bigl(\lambda + \frac{2}{t} + \frac{2}{J}\Bigr) M \le (3 + \lambda d)(I + Z),
\]
using $(\lambda + 2/t + 2/J)L \le \lambda d(\ln B - 1)$ and $1 + 2/J + (\lambda + 2/t + 2/J)/(\ln B - 1) < 2$.
\end{proof}

\begin{theorem}[Deletions-Only: Free vs.\ Prescribed Initialization]\label{thm:del-sep}
On weighted spiders:
\begin{enumerate}[leftmargin=1.5em,itemsep=1pt]
  \item \textbf{Free Greedy Initialization (PA):} Initializing by greedy minimum-density stars and running the repair loop of Theorem~\ref{thm:spider-pa-K} with $B = e^4$ achieves ratio $e^4 H_K$ in at most $8$ PA edits per deletion.
  \item \textbf{Prescribed Initial Optimum (Impossibility):} For any fixed $s$ and finite $\rho(K,n)$, there is a spider with a unique optimal initial solution such that a single deletion violates either budget $s$ or ratio $\rho$ (even for algorithm-chosen exact initialization with positive incidences).
\end{enumerate}
\end{theorem}

\begin{proof}
For (1), let $g_x$ be the greedy birth price of $x$. For any repair star $X$ of size $m$ and density $q$, its $j$-th largest baseline satisfies $g_{(j)} \le mq/j$ (since all top-$j$ members were available at the first greedy step meeting them). Using $\Psi_{\mathrm{del}} = \sum_{x \in A^+} [\ln(p_x/g_x)]_+$, each deletion adds $\le 1$, survivor increases cost $\le m$, and movers lose at least $\sum_{j=1}^m (\ln B - [\ln(g_{(j)}/q)]_+) \ge m(\ln B - 1) - \sum_{j=1}^m \ln(m/j) \ge m(\ln B - 2) = 2m$. Thus $2M \le D$, giving $\le 8D$ edits and ratio $e^4 H_K$.

For (2), take $m > s$ ordinary clients and $1$ special client, hub $h$ of cost $W > 2\rho + 2$ covering all, hub $f$ of cost $1$ covering only ordinary clients, and incidence costs $1/m$. Initially $h$ is forced for all clients; deleting the special client drops optimum to $2$, forcing $h$ to close and $\ge m + 1 > s$ new arcs to be installed.
\end{proof}

\begin{theorem}[$n$-Independent Worst-Case Spider Tradeoffs]\label{thm:spider-wc-K}
On weighted spiders (polynomial time, exact assignments):
\begin{enumerate}[leftmargin=1.5em,itemsep=1pt]
  \item \textbf{Free-Start Deletions:} At most \textbf{$10$ WC edits} per deletion achieve ratio $\exp(O(\sqrt{\ln K \ln\ln K})) = K^{o(1)}$.
  \item \textbf{Mixed Updates:} For any integer $a \ge 1$, at most \textbf{$\max(14, 4a+2)$ WC edits} per update achieve ratio $K^{1/a}\exp(O_a(\sqrt{\ln K \ln\ln K}))$ (asymptotic leading exponent $4/s$ as $s \to \infty$, nontrivial already at $s = 14$).
\end{enumerate}
\end{theorem}

\begin{proof}
For $K=1$, maintain cheapest singleton paths directly. Assume $K \ge 2$ and partition all positive singleton costs $\delta_x$ into disjoint classes $[u, Ku)$ by repeatedly picking the smallest unclassified value $u$ and removing all remaining values in $[u, Ku)$. At any boundary with $P = P_r(A) > 0$, all classes whose live members satisfy $\delta_x \le P/K$ have summed class optima at most $P$ (by singleton paths); every other occupied class starts at $u \in (P/K^2, P]$, and since successive starts increase by at least $K$, at most two such classes exist (each of optimum $\le P$). Zero-singleton clients are served permanently for free.

\emph{Part (1) (Decremental Copy, $10$ WC Edits):} Fix $B \ge 16$ and $R = 2$. Within one class $[u, Ku)$, a \emph{decremental copy} runs greedy minimum-density stars at its root on its birth set, bucketing whole stars by birth density into half-open intervals of ratio $R$ starting at $u/K$. Since $\delta_x/K \le q \le \delta_x$ for every greedy choice containing $x$, at most $F = 1 + \lceil 2\ln K / \ln R \rceil$ buckets occur per node. Each bucket of birth size $b$ tracks all surviving birth members (even if physically served elsewhere). Upon first dropping to $m_0 = \lfloor b/B \rfloor > 0$ survivors, it creates one child node on those $m_0$ survivors with all incoming link members marked \emph{pending} (no transfers at creation). A surviving member's chosen hub follows advanced links from the root to the first pending or absent link, using the greedy star there.

On each deletion in the copy, remove the departed identity from all supports and pending lists along its chain, select \emph{only the deepest} previously existing link on its chain that still has pending survivors, and advance up to $2$ pending members there. At depth $1$ below any link, its child node partitions $m_0$ members into buckets whose outgoing links start with at most $m_0/B$ total pending members; iterating by depth, the total initial pending populations of all strict descendants (including future ones) sum to at most $\sum_{i \ge 1} m_0 / B^i = m_0/(B-1)$. Every selection of a strict descendant consumes at least one such pending member. Hence, while a link remains pending after $\ell$ support deletions, at least $\ell - m_0/(B-1)$ deletions selected it and performed $2$ advances each, giving
\[
  2\Bigl(\ell - \frac{m_0}{B-1}\Bigr) < m_0 \implies m = m_0 - \ell > \Bigl(\frac{1}{2} - \frac{1}{B-1}\Bigr)m_0.
\]
For $B \ge 16$ and $m \ge 1$, this implies $m_0 + 1 \le 4m$, so $b < B(m_0+1) \le 4Bm$ (and $b < B(m+1) \le 4Bm$ before creation or when $m_0 = 0$). In any supplying bucket with lower endpoint $z$, all $m$ survivors were available at the first greedy step touching them, so $zm \le P_r(A')$ for any global live set $A'$ containing the survivors, and the bucket's full birth cost is at most $Rzb \le 4BR\, P_r(A')$. Since each descent shrinks size by at least $B$, the depth is at most $D = \lceil \log_B K \rceil$, yielding total copy cost at most $4BRS\, P_r(A')$ where $S = \sum_{i=1}^{D+1} F^i$. Across classes, total cost is at most $12BRS\, P_r(A)$. Choosing $B = \max\{16, \lceil \exp(\sqrt{\ln(2K)\ln(2+\ln(2K))}) \rceil\}$ gives $\ln(BRS) = O(\sqrt{\ln K \ln\ln K})$. Each deletion drops $\le 2$ external arcs and performs $\le 2$ advances ($\le 8$ edits), totaling $10$ WC edits.

\emph{Part (2) (Insertion Clock and Shared Deletion Service):} Run an independent clock counting \emph{only insertions} in each positive class. Set $M = \lceil K^{1/a} \rceil$, $N_i = M^i$, and $T_i = \sum_{j=1}^i N_j$ ($T_0 = 0$). An insertion creates a level-$0$ singleton copy. For each aligned block of $N_i$ insertions ending at $e$ ($1 \le i \le a$), start a merge job at clock $e + T_{i-1}$ and finish it at $e + T_i$: freeze the surviving identities of its $M$ completed child copies (plus the preceding completed top copy at $i=a$), build one fresh decremental copy on this list, and transfer $1$ list position per insertion slot over the next $N_i$ insertion slots (skipping vanished identities; using source choice before transfer and destination choice after, discarding sources upon completion). Since lists have length $\le N_i$ (and $\le K \le N_a$ at the top), every job finishes on schedule, each live client belongs to at most $2$ copies at once (one source and one destination), and at most $(2M+1)a + 2 \le 5aM$ copies coexist per class.

On a deletion (which does not tick the clock), the departed identity belongs to at most $2$ copies. Select the deepest unfinished link in each. If only $1$ link is selected, give it $2$ advances. If $2$ links are selected, give $1$ advance to each and award a $3$rd advance to the link with larger local debt $v$ (initialized to $0$ per merge), updating $v \leftarrow \max(0, v + 1/4 - e)$ for each selected link (where $e \in \{0,1\}$ indicates the extra award). Under the potential $\sum(2^v - 1)$, when two selected debts have $X = 2^{v_1} \ge Y = 2^{v_2}$, the unclipped change is $(2^{-3/4}-1)X + (2^{1/4}-1)Y \le (2^{-3/4}+2^{1/4}-2)X < 0$, and clipping at $0$ adds at most $1$. Since a merge contains at most $K$ distinct deleted identities, $2^v \le 1 + K$, so $v \le H := \log_2(1+4K)$. Telescoping over $u$ selections shows a link receives at least $u/4 - H$ extra awards per merge (and at least $1$ per selection while waiting). Across at most $2$ merges in a copy's lifetime, $u \ge \ell - m_0/(B-1)$ yields
\[
  m_0 > \frac{5}{4}\Bigl(\ell - \frac{m_0}{B-1}\Bigr) - 2H \implies m > \Bigl(\frac{1}{5} - \frac{1}{B-1}\Bigr)m_0 - \frac{8H}{5},
\]
so $m_0 < 7.5m + 12H$ for $B \ge 16$, giving $b \le (9+12H)Bm$. Summing over $\le 5aM$ copies per class and at most $3$ class-equivalents gives ratio at most $15aM(9+12H)BRS = K^{1/a}\exp(O_a(\sqrt{\ln K \ln\ln K}))$. Insertions perform $\le a$ transfers ($\le 4a+2$ edits) and deletions perform $\le 3$ advances ($\le 14$ edits), proving~(2).
\end{proof}

\section{Layered DAGs and General Directed Metrics}\label{sec:layered}

We now extend worst-case recourse beyond two-hop spiders to depth-$L$ DAGs (physical recourse) and general directed metrics (metric recourse).

\subsection{Bounded-Change Tree Restrictions and Density Oracles}

\begin{definition}[Static Density Interface]\label{def:density-oracle}
A \emph{$\gamma$-approximate density oracle} ($\gamma \ge 1$) takes any nonempty pool $U \subseteq V \setminus \{r\}$ and returns a nonempty $X \subseteq U$ and a rooted witness tree $T$ reaching $X$ (trimmed to paths to $X$) such that $w(T)/|X| \le \gamma \min_{\emptyset \neq Y \subseteq U} P_r(Y)/|Y|$, taking the cheaper of this result and a cheapest singleton. After metric suppression of non-root unassigned unary vertices, $|E(T)| \le c|X|$ with $c = L$ in depth-$L$ DAGs and $c = 2$ in directed metrics.
\end{definition}

\begin{lemma}[Bounded-Change Witness Restriction]\label{lem:witness-restrict}
Given a fixed birth witness tree $T$ and a dynamic subset $X' \subseteq X$ of its assigned clients, one can maintain a rooted tree reaching $X'$ of cost $\le w(T)$ such that each toggle in $X'$ changes at most $\lambda$ arcs, where $\lambda = L$ for physical arcs in depth-$L$ DAGs and $\lambda = 4$ for directed metric arcs. Taking the union over multiple witnesses costs at most the sum of their edits; extracting a single global out-arborescence costs at most twice this sum.
\end{lemma}

\begin{proof}
In a depth-$L$ DAG, take the union of root paths to $X'$; one toggle modifies at most one path of $\le L$ arcs. In a directed metric, retain the root, $X'$, and all branch vertices of their path union in $T$, connecting consecutive retained vertices by metric shortcuts (charging disjoint segments of $T$). Inserting $x$ either splits one retained segment ($2$ edits) or branches off an interior vertex of a segment $ab$, replacing $ab$ by $av, vb, vx$ ($4$ edits); deletion is inverse. For global out-arborescence extraction, assign each witness a unique birth rank and each occurrence its uncompressed depth in $T$. At every physical non-root vertex, select the incoming occurrence minimizing $(\text{witness rank}, \text{head depth}, \text{ID})$. Following selected parents strictly decreases the first two keys lexicographically (skipping suppressed zero-loop chains), ensuring reachability from $r$. A parent changes only when an incoming offer at its head changes, costing at most $2$ edits per changed occurrence arc.
\end{proof}

\begin{lemma}[Polynomial-Time Layered and Metric Density Oracles]\label{lem:layered-oracles}
Definition~\ref{def:density-oracle} admits deterministic oracles with:
\begin{enumerate}[leftmargin=1.5em,itemsep=1pt]
  \item $\gamma = 4^L$ in $n^{O(L+1)}$ time on depth-$L$ DAGs;
  \item $\gamma = 4^h(2h\lceil K^{1/h} \rceil + 1)$ in $n^{O(h+1)}$ time on general directed metrics (for any fixed integer $h \ge 1$).
\end{enumerate}
\end{lemma}

\begin{proof}
For height $i$, return $v$ at cost $0$ if $v \in U$ (else fail at $i=0$). For $i \ge 1$, try each outgoing arc $vu$ of cost $a$: repeatedly invoke height-$(i-1)$ at $u$ on the remaining pool, removing returned clients until failure or exhaustion, and test every nonempty prefix union with $vu$ added (trimming by minimum-hop BFS to preserve height). In an optimal height-$i$ tree, some first branch of cost $a+C$ serving $p$ clients has density at most the tree average. Until the trial for that arc selects $\ge p/2$ clients, at least $p/2$ branch clients remain, so by induction every recursive call through the crossing has density $\le 2 \cdot 4^{i-1} C/p$, while $a$ adds $\le 2a/p$, giving total density $\le 4^i(a+C)/p$.

For~(2), order the terminals of an optimal metric out-tree in preorder, pad to $b^h$ slots ($b = \lceil K^{1/h} \rceil$), and recursively bisect into $b$-ary blocks, labeling nonempty blocks by the LCA of their terminals (and the top by $r$) and linking parent labels to child labels by metric shortcuts. Every original tree arc corresponds to a descendant interval; a shortcut crosses it only if its child block lies inside the interval and its parent block straddles an interval boundary (at most $2$ parents per non-top level, each with $\le b$ children, plus $\le b$ at the top), paying each arc at most $2hb + 1$ times. Applying~(1) at height $h$ and compressing unary Steiner vertices yields~(2).
\end{proof}

\subsection{Deterministic Adaptive Worst-Case Recourse}

\begin{theorem}[Calendar of Greedy Prefixes]\label{thm:greedy-calendar}
Given a $\gamma$-approximate density oracle (Definition~\ref{def:density-oracle}) and restriction cost $\lambda$ (Lemma~\ref{lem:witness-restrict}), let $J = \lceil \log_2 K \rceil$. From empty or free greedy initialization, there is a deterministic adaptive algorithm achieving competitive ratio $84(1+J)\gamma$ with at most $14(J+1)$ surviving-client reassignments per update---hence at most $\lambda(28(J+1)+1)$ WC union edits and $2\lambda(28(J+1)+1)$ WC out-arborescence edits. In particular:
\begin{itemize}[leftmargin=1.5em,itemsep=1pt]
  \item Depth-$L$ DAGs: $O(4^L\log(2K))$ ratio in $O(L\log(2K))$ WC physical edits (polynomial time for fixed $L$).
  \item General directed metrics: $O(4^h h K^{1/h}\log(2K))$ ratio in $O(\log(2K))$ WC metric edits (polynomial time for fixed $h$), and $O(\log(2K))$ with exhaustive exact density.
\end{itemize}
\end{theorem}

\begin{proof}
Use periods $p = 2^J, 2^{J-1}, \dots, 1$. For $p > 1$, a job starts at every nonnegative multiple $s$ of $p$ and finishes at $s+p$ (period-$1$ jobs run instantaneously at every step). Each job stores a pointer to the latest \emph{finished} job of period $2p$ at its start, forming a frozen chain to the top. The top sees the full live set; every lower job sees live identities outside the frozen selected sets of its pointer chain. It runs greedy repeatedly while $> 5p$ clients remain (at $p=1$, greedy selects all), issuing one proposal per selected client with expiration $s + 4p$ (or $s$ at $p=1$). For $p > 1$, process up to $14$ positions per step over $s+1, \dots, s+p$. Each live client keeps the processed proposal of largest expiration (breaking ties by permanent ID) and updates its witness only when this key increases.

\emph{Capacity:} The period-$2p$ parent started at $a$ with $0 \le s - a < 4p$, leaving $\le 10p$ unselected clients plus $< 4p$ arrivals since $a$, so $\le 14p$ clients enter each job and all proposals are processed by $s+p$.

\emph{Coverage:} Tracing the instantaneous period-$1$ job at time $t$ backward along frozen pointers, the period-$p$ ancestor ($p>1$) has age $< 2(2+4+\dots+p) = 4p - 4$, so it is finished, unexpired, and covers every live client jointly with the chain. Thus no expiration triggers repair work, and at most $14(J+1)$ proposals change assignments per step.

\emph{Cost:} Any job still supplying a proposal at time $t$ started at most $4p$ steps ago, so at every greedy step ($p>1$), $> 5p - 4p = p$ of its available clients are still live at $t$, bounding its density by $\gamma P_r(A_t)/p$ and total job cost by $14\gamma P_r(A_t)$ (and similarly at $p=1$ by singleton testing). At most $5$ start times plus the time-$0$ initialization contribute per period, summing to $84(J+1)\gamma P_r(A_t)$. Applying Lemma~\ref{lem:witness-restrict} completes the proof.
\end{proof}

\begin{theorem}[Fixed-Budget WC Recourse via Decoupled Depths]\label{thm:decoupled-wc}
For any $\gamma$-approximate density oracle, restriction cost $\lambda$, merge depth $a \ge 1$, deletion depth $D \ge 1$, and $\eta > 0$, there is a deterministic adaptive algorithm achieving ratio $O_{a,D,\eta}(\gamma K^{1/a + 1/D + \eta})$ with at most $a + 2D + 2$ surviving reassignments per update---yielding $O_d(\gamma K^{2/d})$ ratio in $O(\lambda d)$ WC edits (setting $a=d$, $D=d+1$, $\eta = 1/(d(d+1))$).
\end{theorem}

\begin{proof}
Assume $K \ge 2$ (else use singletons). Partition positive singleton distances $\delta_x$ into classes $[u, Ku)$ as in Theorem~\ref{thm:spider-wc-K}. Set $M = \lceil K^{1/a} \rceil$, $B = \lceil K^{1/D} \rceil$, and $R = K^\eta$. Within a class, every greedy group containing $x$ has density in $[\delta_x/K, \delta_x] \subseteq [u/K, Ku)$, so price intervals of ratio $R$ produce at most $F = \lceil 2/\eta \rceil + 1$ buckets per node.

In a single decremental snapshot of depth $\le D$, each bucket of birth size $b$ creates a child node on its $m_0 = \lfloor b/B \rfloor > 0$ survivors when support first reaches $m_0$ (all incoming link members pending). On each subsequent support deletion, remove the identity along its entire chain, advance $1$ pending member at every existing link on that chain, and pass $1$ token upward from the deepest existing link. Each link consumes every $2D$-th token it receives (performing $1$ extra advance) and passes all other tokens upward. Each deletion changes at most $D+1$ surviving choices in the snapshot.

Fix any link after $\ell$ subsequent support deletions. Every strict descendant link was created no earlier than this link, so at each of the $< D$ deeper depths, total token receptions inside the subtree are at most $\ell$, hence consumptions at that depth are at most $\ell/(2D)$. Thus at least $\ell - D \cdot \ell/(2D) = \ell/2$ tokens reach the link, causing at least $\lfloor \ell/(4D) \rfloor$ extra advances. While pending members remain, $m_0 > \ell + \lfloor \ell/(4D) \rfloor$, so $m = m_0 - \ell > \ell/(4D)$ and $m_0 + 1 \le (4D+1)m$, whence $b < B(m_0+1) \le (4D+1)Bm$. By the first-intersection greedy bound $zm \le \gamma P_r(A')$, the full snapshot (and any restriction of it) costs at most $(4D+1)BR\gamma(\sum_{i=1}^{D+1} F^i) P_r(A')$.

Now run a merge calendar per class advancing on every class update (with deletions contributing empty level-$0$ records): with $N_i = M^i$ and $D_i = \sum_{j=1}^i N_j$, each level-$i$ job ($1 \le i \le a$) freezes the survivors of its $M$ child snapshots (plus the preceding top snapshot at $i=a$), builds one fresh decremental snapshot, and transfers $1$ position per slot over $N_i$ slots (keeping sources and destination updated on deletions). Each live client belongs to at most $2$ snapshots, and at most $5aM$ snapshots coexist per class. Summing over classes gives ratio $O_{a,D,\eta}(\gamma M B R) = O_{a,D,\eta}(\gamma K^{1/a + 1/D + \eta})$. Each update causes at most $2(D+1)$ deletion advances (across $\le 2$ copies) plus $a$ transfers, i.e., $\le a + 2D + 2$ surviving reassignments. Applying Lemma~\ref{lem:witness-restrict} yields $O(\lambda(a+2D))$ WC edits.
\end{proof}

\begin{theorem}[Fast Layered DAGs with Bounded Path Multiplicity]\label{thm:layered-mult}
On a depth-$L$ DAG where every demand has at most $F$ distinct simple root paths, there is a deterministic adaptive algorithm achieving $O(F\elln)$-approximation, $5L$ WC physical union edits ($10L$ for an out-arborescence), and $O(FL\elln)$ worst-case update operations after polynomial preprocessing (for fixed $L$).
\end{theorem}

\begin{proof}
Unfold the depth-$L$ DAG into the trie $\mathcal{T}$ of all simple root paths to possible demands, marking a copy at each path endpoint for its demand. Each trie edge represents its underlying physical arc; $\mathcal{T}$ has at most $1 + nFL$ nodes (polynomial for fixed $L$) and any optimal physical out-tree lifts without arc duplication ($A_0 = 1$).

At each dyadic price $p$ (window $p \le \delta_x \le np$), maintain live loads $l_e \le c_e$ on trie edges (summing stored deposits of active members of $S_p$) and epoch maxima $v_e$ (resetting $v_e \leftarrow l_e$ on expiration). Declare an in-window demand $x$ covered if some copy path has $\sum_{e \text{ on path}} (c_e - v_e) < p$. On uncovered in-window admission, compute a deposit of total mass $p$ along each of $x$'s $\le F$ copy paths (filling remaining capacities $c_e - l_e$ in fixed order against the same pre-admission loads) and commit the edgewise maximum of these $\le F$ deposit vectors, updating $l_e$ and $v_e$. On departure, subtract $x$'s stored deposit vector from $l_e$. Each admission or replay spends at most $Fp$ in new mass, so $\sum_e v_e \le FpB$ over an epoch of $B$ replays and admissions. Conversely, for $p \ge P_r(A)/n$, every member of $S_p$ is in-window and its chosen copy in a lifted optimal tree received deposit $p$ along its path, giving $p N_p \le P_r(A)$ and $\sum_p p N_p = O(\elln) P_r(A)$.

Combine this cover with Algorithm~1 using two unconditional highest-price refreshes per update (Lemma~\ref{lem:suffix-acct} gives $2t \le G \le 17X/15$, bounding current and still-used expired epoch costs by $O(F\elln) P_r(A)$ plus $p$ per assigned user). To achieve $O(FL\elln)$ worst-case update time, precompute the trie, path lists, and $O(\elln)$ relevant prices per demand, and maintain epoch maxima $v_e$ lazily via epoch IDs (initializing $v_e \leftarrow l_e$ on first touch in a new epoch, as in Theorem~\ref{thm:spider-freq}). Scanning a demand's $\le F$ paths of length $\le L$ takes $O(FL)$ time per price using temporary vertex marks. Publishing the union of chosen paths (via arc reference counts) changes at most $5L$ arcs per update ($1$ external $+ 2$ refreshes $\times 2$ path toggles); selecting an arbitrary minimum-ID incoming arc per reached non-root vertex yields a valid out-arborescence by acyclicity in at most $10L$ edits and $O(L\log n)$ heap work.
\end{proof}

\subsection{Fractional Cut Replay, Oblivious Polylog Rounding, and Barriers}

\begin{theorem}[Deterministic Fractional Replay on Stored Cuts]\label{thm:frac-replay}
Let $\mathcal{N}$ be a rooted network with $m$ arcs, costs $c_e$, and one target group per demand, admitting a comparison solution of cost $\le A_0 P_r(A)$. Set $J = \lceil \log_2(4m+4) \rceil$. At dyadic price $p$ (window $p \le \delta_x \le np$), treat arcs with $c_e < p$ as having permanent capacity $1$; for $c_e \ge p$, set $b_e = \lceil c_e/p \rceil + J$ and maintain live counts $d_e$ of stored violated group cuts and epoch maxima $x_e$ of $g_e(d_e) = (I(Jd_e/b_e)-1)/(2^J-1)$. On each in-window admission (when min-cut $< 1$), store one violated cut and increment $d_e$ along it; on departure, subtract it; on reset, replay stored cuts in order without recomputing min-cuts. Then over any epoch of $B$ replays and admissions,
\[
  \sum_{e : c_e \ge p} c_e x_e \le 8JpB, \qquad \sum_p p N_p = O(A_0 J \elln)\, P_r(A).
\]
\end{theorem}

\begin{proof}
Each stored cut had sum of current-count values $< 1$ on its strict admission prefix; removing departed predecessors preserves this inequality at replay even if other cuts become cheaper. Hence $d_e \le b_e$ and the slope bound of Lemma~\ref{lem:spider-cover} yields $\sum_{c_e \ge p} c_e \Delta x_e \le 8Jp$ per admission or replay. For $p \ge P_r(A)/n$, every member is in-window and its stored cut crosses the comparison solution on at least one expensive arc, so $p N_p \le p \sum_{e \in T: c_e \ge p} d_e \le (J+2) A_0 P_r(A)$; summing over $O(\elln)$ prices proves the second bound.
\end{proof}

\begin{theorem}[Oblivious Mixed Updates with Unconditional Worst-Case Edits]\label{thm:oblivious-polylog}
Running Algorithm~1 with two unconditional highest-price refreshes over the path trie of height $h$ (Theorem~\ref{thm:frac-replay}) paired with monotone independent conditional tree rounding yields, against any \emph{oblivious} update sequence, expected ratio $O(A_0 J \elln [h + h^2 \elln J^2])$ at every boundary with \emph{unconditional} WC edits: $5h$ union / $10h$ out-tree physical edits on depth-$h$ DAGs ($n^{O(h)}$ time, $A_0 = 1$), and $O(\elln^{11})$ expected ratio in $20$ union / $40$ out-tree WC metric edits on general directed metrics (quasipolynomial time, $h = \lceil \log_2(2n) \rceil$, $A_0 = 4h$). Using the rotating virtual anchor of Theorem~\ref{thm:planar-scss}, general oblivious SCSS achieves $O(\elln^{11})$ expected ratio in $O(1)$ WC metric edits.
\end{theorem}

\begin{proof}
First consider a single epoch on a height-$h$ rooted tree $\mathcal{T}$ of $m$ arcs with a fixed (oblivious) nondecreasing capacity history $x_e \in [0,1]$. Replace capacities by ancestor minima (preserving all root-to-group flows), zero out values $< 1/(2m)$ (losing at most $1/2$ unit of flow), and round remaining positive capacities down to powers of $2$ (retaining at least $1/4$ unit of flow). Write $y_v$ for the rounded capacity of $v$'s incoming arc ($y_r = 1$). Along any root-to-node path, the ancestor vector changes at most $O(h\log(2m))$ times across the entire epoch.

For one independent trial, draw $U_v \sim \mathrm{Unif}[0,1]$ independently for each non-root $v \in \mathcal{T}$. At any snapshot, include $v$ iff its parent is included, $y_v > 0$, and $U_v \le y_v / y_{\mathrm{parent}(v)}$, and maintain the monotone union of all snapshots. At any single snapshot, $\Pr[v \text{ included}] = y_v$; by a union bound over the $O(h\log(2m))$ distinct ancestor-vector states along the path to $v$, the probability that $v$ is ever included in the trial is at most $O(h\log(2m))\, y_v^{\mathrm{final}}$. For any queried group with flow $a = 1/4$ (truncated at first group vertices with mass $f_v$), let $Z = \sum_{f_v > 0} (f_v / y_v) \one\{v \text{ included}\}$. Then $\E[Z] = a$, and since $\Pr[v, w \text{ both included}] = y_v y_w / y_{\mathrm{lca}(v,w)}$, grouping $w$ by ancestor $b = \mathrm{lca}(v,w)$ gives $\sum_w f_w / y_{\mathrm{lca}(v,w)} \le h + 1$ (as descendant mass below $b$ is $\le y_b$), so $\E[Z^2] \le a(h+1)$. By Cauchy--Schwarz, $\Pr[Z > 0] \ge \frac{a^2}{a(h+1)} = \frac{1}{4(h+1)}$. Running $\lceil 24(h+1)\ln(2n) \rceil$ independent trials misses a fixed queried group with probability $\le n^{-5}$ and incurs expected expensive arc cost $O(h^2 \elln \log(2m)) \sum_{c_e \ge p} c_e x_e$.

Now run Algorithm~1 with Theorem~\ref{thm:frac-replay} and two unconditional highest-price refreshes per update. All memberships, expirations, and refresh priorities depend solely on the deterministic fractional state (independent of the rounding coins). When a fractional proposal succeeds at $2z$, assign the client a witnessing path from the rounded union; if all trials miss, fall back to a fixed shortest path (costing $\le np$ by the window) as a separate singleton witness without altering logical state. By Lemma~\ref{lem:suffix-acct}, $2t \le G \le 17X/15$ in every busy suffix, so $\sum z B_z$ over current and still-used expired epochs is $O(\sum z N_z)$. By coin-independence at any fixed boundary, taking expectations over active/expired epochs via Theorem~\ref{thm:frac-replay} yields expected cost
\[
  O\bigl(A_0 J \elln [h + h^2 \elln J^2]\bigr)\, P_r(A),
\]
including $hp$ per user for cheap arcs and $n^{-5} \cdot np$ per live fallback. Unconditional WC edits follow from Lemma~\ref{lem:witness-restrict} ($5h/10h$ physical on depth-$h$ DAGs; $20/40$ metric via compressed restricted tries).

For general directed metrics, set $h = \lceil \log_2(2n) \rceil$ and apply binary-block preorder height reduction (as in Lemma~\ref{lem:layered-oracles} with $b = 2$): each original arc of an optimal out-tree is crossed by at most $2$ parent blocks per non-top level (each contributing $\le 2$ shortcuts) plus $\le 2$ at the top, giving $A_0 = 4h$, trie size $n^{O(h)}$, $J = O(\elln^2)$, and expected ratio $O(\elln^{11})$. Plugging into Theorem~\ref{thm:planar-scss} (whose anchor rotations and transfers are coin-independent) gives $O(\elln^{11})$ expected ratio in $O(1)$ WC metric edits for oblivious SCSS.
\end{proof}

\begin{barrier}[Physical Flow-LP and Adaptive Rounding Obstructions]\label{bar:lp-adaptive}
Two structural obstructions separate oblivious trie rounding from deterministic adaptive polylog algorithms on general digraphs:
\begin{enumerate}[leftmargin=1.5em,itemsep=1pt]
  \item \textbf{Depth-$4$ Physical LP Gap:} Even offline, depth-$4$ DAGs (and their metric closures) have an $n^{\Omega(1)}$ integrality gap relative to physical flow LPs (specializing~\cite{LL22} on $100u$-element ground sets with $u$-set layer $A$, $2u$-set layers $B \to B'$, and $u$-set demands $C$ at capacity $1/\binom{99u}{u}$).
  \item \textbf{Depth-$2$ Adaptive Support-Preserving Rounding Barrier:} Any online rounder on a height-$2$ tree required to use only positive-capacity edges, retain purchases, and reach every group at flow $1$ pays $\Omega(\sqrt{n})$ times final fractional cost against an adaptive adversary (take $2b$ unit root children at capacity $1/b$, each with $b$ leaves of cost $1/b$; while $< b$ children are bought, raise leaf capacities to $1/b$ on $b$ unbought children for the next group, forcing $b$ openings against fractional cost $\le 3$ on $n = \Theta(b^2)$ vertices).
\end{enumerate}
\end{barrier}

\section{Unrestricted Planar Digraphs: Polylogarithmic Ratio in Constant Worst-Case Edits}\label{sec:planar}

When asymmetry is unrestricted ($\alpha = \infty$), forgetting arc directions fails completely. Nevertheless, on planar digraphs we obtain two complementary worst-case guarantees: (i) deterministic, adaptive, polynomial-time $O(\elln^6)$-approximation in \textbf{constant worst-case metric edits} ($36$ for a reachability union, $72$ for a true out-arborescence, and $O(1)$ for root-free SCSS), and (ii) $O(\log^2(2K))$-approximation in $O(\log(2K))$ worst-case metric edits.

\subsection{Binary-Interval Planar Separator Hierarchy}

Set aside clients with $\delta_x = 0$ via permanent free direct shortcuts. At a dyadic price $p > 0$, consider only clients in the window $p \le \delta_x \le np$ (others always fail the test and cause no purchases). A price epoch begins with reached set $R = \{r\}$, enlarged monotonically by buying directed paths from reached vertices. A client $x$ in the window passes the coverage test if $d_G(R, x) \le p$ (saving a witnessing reached vertex and one final shortcut of length $\le p$). Each failed admission advances an epoch clock, assumed to have at most $T = 64n$ admissions (justified in Section~\ref{sec:planar-mixed}).

Our sole external planar structural input is the three-path shortest-path separator of Chekuri, Jain, Kulkarni, Zheng, and Zhu~\cite[Lemma~1.4]{CJK+24}: in any planar digraph with a root reaching all vertices and nonnegative vertex weights, there exist three shortest directed paths from the root whose removal leaves every weakly connected component with at most half the total vertex weight.

\begin{algobox}{Algorithm 2: Binary-Interval Separator Cover at Price $p$}
Pad $T = 64n$ to a power of two $T' \in [T, 2T)$. For each aligned dyadic interval $I \subseteq [1, T']$ and each scale $g = 2^j p$ ($1 \le j \le \lceil \log_2 n \rceil$), initialize a separate structure immediately before the first admission in $I$:
\begin{enumerate}[leftmargin=1.5em,itemsep=2pt]
  \item \textbf{Snapshot Contraction:} Contract the current reached set $R$ (weakly connected) to a single source $s_0$ and retain the induced forward ball of radius $g$ from $s_0$. Freeze this planar graph for the duration of $I$, with unit weights on all non-source vertices.
  \item \textbf{State Splitting:} Each state consists of a contracted source and $\le n$ vertices within forward distance $g$. Route each failed in-window admission $x$ to the unique current unsplit state containing $x$ (if present), once per active $(I, g)$. After $g/p$ failed admissions have been routed to a state, compute three shortest directed paths from its source halving all residual weak components~\cite[Lemma~1.4]{CJK+24}, buy their lifted physical paths (each starting from the actual reached tail of its first exiting arc) into $R$, contract the separator into the source, and replace the state by one child per nonempty residual weak component.
  \item \textbf{Cleanup:} Discard the structures of interval $I$ when $I$ ends, retaining all vertices purchased into $R$.
\end{enumerate}
\end{algobox}

\begin{lemma}[Separator Purchase Cost]\label{lem:planar-cost}
After $B \le 64n$ failed admissions in an epoch at price $p$, the total cost of all physical arcs purchased by Algorithm~2 is $O(p B \elln^2)$.
\end{lemma}

\begin{proof}
Every state split buys three shortest paths of length $\le g$ each (total cost $\le 3g$) against $g/p$ distinct failed admissions routed to that state; each admission is spent at most once per $(I,g)$ structure. Since every clock tick lies in $O(\elln)$ aligned binary intervals $I$ and there are $O(\elln)$ scales $g$, total purchase cost is at most $O(\elln^2) \cdot 3pB = O(pB\elln^2)$.
\end{proof}

\begin{lemma}[Hereditary Planar Price Bound]\label{lem:planar-hereditary}
For every subset $Y$ of in-window failed admissions on distinct vertices with $P_r(Y) \le np$,
\[
  p|Y| = O(\elln^3)\, P_r(Y).
\]
\end{lemma}

\begin{proof}
Fix an optimal physical out-tree $O$ for $Y$ of cost $C = P_r(Y)$. We track residual rooted forests (with all roots already in $R$) paired with a starting clock position and designated future admissions in $Y$. If a piece has residual cost $\le p$, none of its designated admissions can fail (as $d_G(R, x) \le p$). Otherwise assign it the smallest scale $g = 2^j p$ with residual cost in $(g/2, g]$, starting with $O$ at clock $1$.

For a piece at scale $g$, decompose its remaining clock suffix into at most $1 + \log_2 T' = O(\elln)$ maximal disjoint aligned binary intervals in chronological order. At the start of each interval $I$, trim every remaining demand path down to its suffix after its last visit to the current reached set $R$, and take the union of these suffixes rooted at the contracted source $s_0$. Since total suffix cost is $\le g$, the entire union lies inside the frozen radius-$g$ ball of $(I, g)$. If the residual cost drops to $\le g/2$, immediately dispatch the piece to a smaller scale.

Inside $(I, g)$, at most $g/p$ designated admissions occur before the current state splits (or before $I$ ends). At a split, remove prefixes through the last contact with the newly bought separator or source; the surviving suffixes in distinct residual weak components are edge-disjoint, so their costs sum to at most the preceding cost. At most one child component has cost $> g/2$; continue tracking only that heavy child in $(I, g)$ (carrying its original surviving edges across interval boundaries if needed), and dispatch all lighter children ($\le g/2$) to smaller scales starting at the next clock tick.

Because each split halves the vertex count of the heavy child, at most $1 + \lceil \log_2 n \rceil = O(\elln)$ states are visited per interval, and $O(\elln)$ intervals are traversed per piece, charging at most $O(\elln^2 g)$ in $p$-units to a single scale-$g$ piece before all its mass is dispatched to smaller scales. Because dispatching partitions edge sets and a heavy child is never restarted at scale $g$, all distinct pieces ever created at a fixed scale $g$ are pairwise edge-disjoint in $O$, so their scales sum to at most $2C$. Summing over all $O(\elln)$ scales gives $p|Y| = O(\elln^3 C)$.
\end{proof}

\begin{lemma}[Planar Publication and Occurrence Compression]\label{lem:planar-pub}
An epoch of Algorithm~2 with $B$ admissions supports any dynamic subset of its assigned clients at cost $O(pB\elln^2)$ plus $p$ per assigned client, with at most $4$ directed metric-arc occurrence edits per client toggle.
\end{lemma}

\begin{proof}
Maintain a single permanent first-discovery out-tree $T_R$ on $R$ in purchase order (skipping incoming arcs to already-reached vertices; the entire prefix is retained until the epoch is discarded). For each assigned client $x$ using witness $v \in R$ with $d_G(v,x) \le p$, attach a private leaf labeled $x$ to $v$ of length $d_G(v,x)$. Compressing the restricted subtree for the currently assigned clients (retaining $r$, active leaves, and branch vertices, and replacing intervening paths by metric shortcuts) charges disjoint segments of $T_R$, costing at most $w(T_R) + p|\text{assigned}| = O(pB\elln^2) + p|\text{assigned}|$. Each leaf toggle creates or removes at most one fork, costing at most $4$ metric-arc edits exactly as in Lemma~\ref{lem:witness-restrict}.
\end{proof}

\subsection{Replay-Free Mixed Updates and Constant Worst-Case Recourse}\label{sec:planar-mixed}

Because Algorithm~2 does not require ordered replay, we eliminate replay completely using a clean reset-and-reinsert priority queue.

\begin{algobox}{Algorithm 3: Replay-Free Mixed Planar DST ($O(\elln^6)$ Ratio, $O(1)$ WC Edits)}
Each positive live client is either \emph{current} (counted in $N_z$) or \emph{pending}. For each dyadic $p$, maintain an epoch of Algorithm~2 with counter $B_p$. A current client at price $z$ belongs to the current admission epoch at $z$ and uses the current proposal epoch at $2z$ (or a direct singleton costing $< 2z$, still scheduled as dependent on index $2z$).
\begin{enumerate}[leftmargin=1.5em,itemsep=2pt]
  \item \textbf{Insert $x$:} Descend dyadically from the largest $u \le \delta_x$ while covered. At the first failure $z$, admit $x$ into epoch $z$, assign $x$ the last successful proposal at $2z$ (or singleton if none), and mark $x$ current at $z$.
  \item \textbf{Delete $x$:} Remove $x$'s published assignment and cancel any pending job for $x$.
  \item \textbf{Expiration (repeated after each external operation):} Whenever $B_p > 16(N_p + N_{p/2})$, mark all current clients at prices $p$ and $p/2$ as \emph{pending} (removing them from $N_p, N_{p/2}$ immediately while freezing their published assignments), and reset index $p$ to a fresh empty epoch ($B_p \leftarrow 0$).
  \item \textbf{Service:} Execute up to $4$ pending jobs per external update, always choosing the highest pending assigned price $z$. A job replaces the client's old assignment by running a fresh insertion from scratch (allowing price decreases).
\end{enumerate}
\end{algobox}

\begin{lemma}[Replay-Free Queue Bound]\label{lem:planar-queue}
For any dyadic $q$ with pending work at prices $\ge q$ at the current boundary, let $H_q$ sum all counters expired at indices $\ge q$ since the last update boundary with no pending work at prices $\ge q$. Let $V_q$ count lifetimes that were current at that earlier boundary with price $\ge q/2$ and are still live now. Then $H_q = O(V_q)$.
\end{lemma}

\begin{proof}
Let $t$ be the number of elapsed updates and $U_0$ the full current population at prices $\ge q/2$ at the starting boundary. Initial counters at indices $\ge q$ sum to at most $\sum_{p \ge q} 16(N_p + N_{p/2}) \le 32 U_0$. Each external update or job reinsertion increments at most one counter by $1$, and a fresh insertion increases its own threshold by $\ge 16$ while lowering none, so it cannot trigger an expiration. Hence once the suffix queue empties during service, it remains empty until the next external update, so all $4t$ service slots execute suffix jobs. Because every suffix expiration creates at most $B_p / 16$ jobs at indices $\ge q$, we obtain
\[
  64t \le H_q \le 32 U_0 + 5t.
\]
Every initial lifetime in $U_0$ that is no longer live required a distinct external deletion, so $U_0 \le V_q + t$. Substituting gives $27t \le 32 V_q$, whence $H_q \le 32(V_q + t) + 5t = O(V_q)$.
\end{proof}

\begin{theorem}[Polylogarithmic Planar DST in Constant Worst-Case Edits]\label{thm:planar-const-wc}
On any planar digraph $G$ (with unrestricted asymmetry $\alpha = \infty$), Algorithm~3 runs deterministically in polynomial time and space against an adaptive adversary, maintains an $O(\elln^6)$-approximate rooted DST, and incurs at most \textbf{$36$ worst-case metric edits} for a reachability union and \textbf{$72$ worst-case metric edits} for a true out-arborescence.
\end{theorem}

\begin{proof}
Put $P = P_r(A)$ at the current boundary (if $P=0$, only free clients survive). At any earlier boundary, the lifetimes that were current at price $z \ge P/n$ and remain live now lie on distinct vertices, satisfy $z \le \delta_x \le P \le nz$, and were admitted in a single epoch at $z$. By Lemma~\ref{lem:planar-hereditary}, their count is $O(\elln^3 P/z)$; below $P/n$, their count is at most $n$. Summing geometrically over prices $\ge q/2$ gives uniformly over all starting boundaries
\[
  V_q = O\bigl(\min\{n,\; \elln^3 P/q\}\bigr), \qquad \sum_z z N_z = O(\elln^4 P).
\]
Current counters satisfy $\sum_p p B_p \le 48 \sum_z z N_z$, and every counter before expiration is at most $16n + 1 < 64n$, validating the clock $T = 64n$ of Algorithm~2. For each price $q \le P$ with pending clients, their frozen proposals belong to epochs of index $2q$ that are either current or expired during the interval defining $H_q$, and there are at most $H_q/16$ such pending jobs. By Lemmas~\ref{lem:planar-pub} and~\ref{lem:planar-queue}, both frozen epoch costs and pending shortcut/singleton costs sum to
\[
  O(\elln^2) \sum_{q \le P,\;\text{pending at }q} q H_q = O(\elln^2) \sum_{q \le P} q V_q = O(\elln^6 P),
\]
using the trivial bound $n$ below $P/n$ and $O(\elln^3 P/q)$ on the $O(\elln)$ scales in $[P/n, P]$.

Each external update plus $4$ job replacements causes at most $9$ leaf toggles across compressed occurrence trees, giving at most $9 \cdot 4 = 36$ metric union edits by Lemma~\ref{lem:planar-pub}, and at most $72$ metric edits for a global out-arborescence via the $(\text{witness rank}, \text{head depth}, \text{ID})$ parent rule of Lemma~\ref{lem:witness-restrict}.
\end{proof}

\subsection{Rotating Stable Virtual Anchor and Unrestricted Planar SCSS}

To lift rooted DST to root-free SCSS without suffering $\Omega(k)$ recourse when a chosen anchor terminal is deleted, we rotate a \emph{stable virtual anchor} that remains cheap throughout an entire epoch even after it is deleted.

\begin{lemma}[Stable Virtual Anchor]\label{lem:virtual-anchor}
At the start of an epoch on a live set $S$ of size $h \ge 2$, set $q = \lfloor h/2 \rfloor + 1$ and select $a_0 \in S$ minimizing its roundtrip distance $\Delta(a_0, \cdot)$ to its $q$-th closest vertex in $S$ (counting itself). Then for every subsequent live set $A$ with $|A \cap S| \ge q$,
\[
  C(A \cup \{a_0\}) \le 3 C(A).
\]
\end{lemma}

\begin{proof}
Every pair $x, y \in A$ satisfies $\Delta(x,y) \le 2C(A)$ via two simple paths in an optimal SCSS for $A$. Since $|A \cap S| \ge q$, any vertex in $A \cap S$ has $q$ members of $S$ within $\Delta$-radius $2C(A)$, so $a_0$'s ball $Q$ of $q$ closest members in $S$ has radius $R_0 \le 2C(A)$. Because $2q > h$, some $x \in Q$ lies in $A$. Appending both shortest paths between $x$ and $a_0$ to an optimal SCSS for $A$ costs at most $R_0 \le 2C(A)$ and keeps all internal vertices in the same strong component.
\end{proof}

\begin{theorem}[Rotating-Anchor SCSS Transfer and Planar SCSS]\label{thm:planar-scss}
Suppose both orientations $G$ and $G^{\top}$ admit a rooted DST algorithm with ratio $\rho$, at most $u$ surviving-client reassignments per step, metric restriction cost $\lambda = 4$, and private logical initialization. Then fully-dynamic root-free SCSS admits ratio $\max\{31, 12\rho + 8\}$ with at most $4\lambda(2u+1) + 32\lambda + 4$ WC metric edits (or $O(1)$ at small-mode switches). In particular:
\begin{enumerate}[leftmargin=1.5em,itemsep=1pt]
  \item \textbf{Planar SCSS ($\alpha = \infty$, Constant WC Edits):} Applying this to Theorem~\ref{thm:planar-const-wc} yields deterministic, adaptive, polynomial-time \textbf{$O(\elln^6)$-approximation in $O(1)$ WC metric edits}.
  \item \textbf{Planar DST \& SCSS (Tighter Ratio in $K$):} Plugging the polynomial-time $O(\log(2|U|))$ planar minimum-density oracle of~\cite[Theorem~5.1]{CJK+24} (with bottleneck-arc rounding to remove spread $D$) into Theorem~\ref{thm:greedy-calendar} and this SCSS transfer yields deterministic, adaptive, polynomial-time \textbf{$O(\log^2(2K))$-approximation in $O(\log(2K))$ WC metric edits} for both planar DST and planar SCSS.
\end{enumerate}
\end{theorem}

\begin{proof}
For $k < 32$, maintain the identifier-order directed cycle on $A$ (empty for $k \le 1$); each arc costs $\le C(A)$, giving cost $\le 31 C(A)$. Upon entering large mode ($k = 32$), choose an anchor $a_0$ via Lemma~\ref{lem:virtual-anchor} and privately initialize outward and reversed rooted structures on $A \setminus \{a_0\}$. Whenever an anchor copy is born at size $h \ge 32$, schedule the next anchor birth after $\ell(h) = \lceil h/8 \rceil$ updates. At that birth (size $h_{\mathrm{new}}$), leave the old copy published, build a fresh anchor copy on the current set, and over the next $\ell(h_{\mathrm{new}})$ updates transfer up to $8$ positions per update from the frozen birth list to the new copy (routing new arrivals directly to the new copy). Both orientations of each live copy track \emph{all} current terminals except its own anchor (treating anchor toggles as idles), while publishing only the compressed paths of its assigned portion; during overlap, add both metric arcs between the two anchors.

An anchor born at size $h \ge 32$ remains active for at most $\ell(h) + \ell(h + \ell(h)) \le 17h/64 + 17/8 < h/2$ updates, so a strict majority of its birth set survives throughout. By Lemma~\ref{lem:virtual-anchor}, each directional rooted optimum is at most $3C(A)$, and the two-way bridge between overlapping anchors costs at most $6C(A)$ via their two live ball witnesses, giving total cost $\le (12\rho + 6)C(A)$. Every published outward vertex lies on a path to an assigned client with a published return path to its anchor, ensuring strong connectivity. Each step modifies at most $4$ rooted structures, performs $\le 8$ transfers ($8 \cdot 4 \cdot 4$ edits), and updates $\le 4$ bridge arcs; at small-mode boundaries, compressed trees on $\le 32$ clients use $O(1)$ arcs.

For~(2), to invoke~\cite[Theorem~5.1]{CJK+24} without spread dependence, try each of the $\le m$ distinct positive arc weights $w_0$ as a bottleneck cutoff: discard heavier arcs, round remaining weights upward in units of $w_0/n$ (mapping zero to $1$ if strictly positive integers are required), and compare true densities across trials. At the maximum arc weight $w_0$ of an optimal density tree, fewer than $n$ arcs add total rounding overhead $\le w_0$, losing at most a factor of $2$.
\end{proof}

\begin{barrier}[Planar Greedy-Oracle, Frozen Full-Cover, and Additive Tree-Cover Obstructions]\label{bar:planar-obs}
Three barriers explain why Algorithm~2's edge-sharing separator hierarchy was necessary:
\begin{enumerate}[leftmargin=1.5em,itemsep=1pt]
  \item \textbf{Sharpness of $\Omega(\log^2 K)$ for Arbitrary Planar Density Oracles:} On a planar spider with a unit common hub and private root arcs of cost $f(i) = \log_2(2i)/i$ for $i=1,\dots,K$, a legal $O(\log(2|U|))$-approximate density oracle can return singleton $j$ on $[j]$, forcing greedy chains to pay $\sum_{j=1}^K f(j) = \Theta(\log^2(2K))$ against optimum $1$.
  \item \textbf{Impossibility of Frozen Full-Cover Solvers:} Even an exact static planar solver (or~\cite{FM23}) cannot freeze its tree across one deletion: the two-hub spider of Theorem~\ref{thm:del-sep}(2) is planar ($K_{2,m+1}$ plus a pendant) and forces $\ge m$ new arcs on a single deletion.
  \item \textbf{Additive Whole-Tree Purchase Barrier:} Buying whole rooted trees additively at one price $p$ (as in Section~\ref{sec:spiders}) with purchase bound $DpB$ and price bound $pB \le R P_r(S_p)$ forces $DR = \Omega(n^{1/3})$ already on planar $3$-layer out-trees (a stem of cost $b$, $b^2$ branches of cost $a > c+1$, and $b$ free leaves per branch).
\end{enumerate}
\end{barrier}

\section{$\alpha$-Asymmetric Digraphs: Sublinear Time, Subquadratic Space, and True Out-Arborescences}\label{sec:asymmetry}

We now turn to strongly connected digraphs $G=(V,E,w)$ with positive distances between distinct vertices and finite asymmetry $\alpha = \max_{u \neq v} d_G(u,v)/d_G(v,u) < \infty$. Directly orienting a dynamically maintained undirected tree away from $r$ fails because a single edge edit in the undirected tree can reverse $\Omega(n)$ directed arcs. We bypass path reversal completely via a cyclic Euler-tour loop-token conversion that simultaneously lifts every bound of~\cite{MBSK26graph} to \emph{true out-arborescences} (DST) and \emph{root-free simple directed cycles} (SCSS) with zero $\alpha$-dependence in update time, space, or worst-case recourse.

\subsection{Admissible Metrics and Cyclic Euler-Tour Path/Cycle Conversion}

\begin{lemma}[Two Admissible Undirected Metrics]\label{lem:admissible}
Let $H$ be the undirected graph obtained by forgetting arc directions in $G$ and retaining the cheapest parallel edge, with shortest-path metric $h_H$, and let $h_R(x,y) := \frac{d_G(x,y)+d_G(y,x)}{1+\alpha}$. For either $h \in \{h_H, h_R\}$,
\[
  d_G(x,y) + d_G(y,x) \le (1+\alpha)\, h(x,y) \quad \forall x,y \in V,
\]
and the undirected Steiner tree optimum satisfies $\ST_h(A \cup \{r\}) \le P_r(A)$ and $\ST_h(A) \le C(A)$.
\end{lemma}

\begin{proof}
Each directed arc of cost $c$ supports forward travel at cost $\le c$ and reverse travel at cost $\le \alpha c$; summing along an $H$-shortest path proves the first inequality for $h_H$ (for $h_R$ it is an equality, and symmetry/triangle inequality follow by adding both directed triangle inequalities). Forgetting directions in an optimal DST (or SCSS) and extracting a spanning tree shows $\ST_h(S) \le P_r(A)$ (resp.\ $C(A)$) since every directed arc dominates its undirected weight under both $h_H$ and $h_R$.
\end{proof}

\begin{theorem}[Simultaneous Euler-Tour Transfer for DST and SCSS]\label{thm:euler-transfer}
Let $h \in \{h_H, h_R\}$ and suppose an undirected dynamic Steiner tree algorithm maintains a tree $T$ spanning $S$ ($S = A \cup \{r\}$ for DST; $S = A$ for SCSS) of weight $w_h(T) \le \rho \cdot \ST_h(S)$. Given $q$ net undirected edge edits to $T$ and $p$ terminal toggles between consecutive boundaries, one can deterministically maintain:
\begin{itemize}[leftmargin=1.5em,itemsep=1pt]
  \item \textbf{For DST:} a simple directed path starting at $r$ through $A \cup \{r\}$ (a true out-arborescence) of weight at most $(1+\alpha)\rho\, P_r(A)$;
  \item \textbf{For SCSS:} a simple directed cycle on $A$ (for $|A| \ge 2$, empty otherwise) of weight at most $\min\{|A|,\; (1+\alpha)\rho\}\, C(A)$,
\end{itemize}
using at most $4q + 3p$ directed metric-arc edits, $O((q+p)\log(2n))$ additional worst-case time, and $O(n)$ additional space.
\end{theorem}

\begin{proof}
Assign every vertex $v \in V$ a permanent zero-length \emph{loop token}, and every edge $xy \in E(T)$ two oppositely directed \emph{traversal tokens} $(x,y)$ and $(y,x)$. Maintain one cyclic Euler word per forest component in a balanced split/join sequence tree (storing parent pointers, subtree sizes, and first/last marked tokens), marking precisely the loop tokens in $S$.

Execute all old-only cuts of $T$ before all new-only links. To link $xy$ joining two components with cyclic words $X$ and $Y$, rotate $X$ and $Y$ to start at the loop tokens of $x$ and $y$, and splice into the single cyclic word $X, (x,y), Y, (y,x)$. To cut a bridge $xy$, rotate to $(x,y), Y, (y,x), X$ and split back into $X$ and $Y$. Crucially, \emph{no word is ever reversed}.

Maintain the cyclic successor relation on marked loop tokens in every component (including self-pairs for single-mark components). Splicing or splitting two marked cycles replaces at most $2$ successor pairs by $2$ others ($4$ edits); toggling a mark changes at most $3$ pairs. Apply a fixed output filter dropping all self-pairs and (for DST only) the single pair entering $r$. Fixed filtering cannot increase symmetric differences, giving at most $4q + 3p$ net directed edits by the triangle inequality. Consecutive published marks partition the doubled traversal of $T$ in traversal order, so by the directed triangle inequality and Lemma~\ref{lem:admissible},
\[
  w(F_t) \le \sum_{xy \in E(T)} \bigl(d_G(x,y) + d_G(y,x)\bigr) \le (1+\alpha)\, w_h(T).
\]
For SCSS, every single arc costs $\le C(A)$, yielding the $\min\{|A|, (1+\alpha)\rho\}$ cap. Each split, join, and rotation takes $O(\log(2n))$ worst-case time across $n + 2|E(T)| \le 3n$ tokens.
\end{proof}

\begin{corollary}[Full Lift of Undirected Graph-Model Guarantees]\label{cor:paper2-lift}
Running the undirected weighted-graph framework of~\cite{MBSK26graph} on $H$ (forgetting arc directions in $\tO(m+n)$ preprocessing, which preserves sparsity, planarity, and $F$-minor-freeness) and applying Theorem~\ref{thm:euler-transfer} yields every row of Table~\ref{tab:master-asymmetric} for both rooted DST (true out-arborescence) and root-free SCSS (simple directed cycle), with zero dependence on $\alpha$ in update time, space, or worst-case recourse, and zero dependence on spread $D$. The same lift transfers every bursty insertion and deletion guarantee of~\cite{MBSK26graph} with coefficient $(1+\alpha)C$, time $U + O((p+q)\log(2n))$, and $\le 4q+3p$ directed edits.
\end{corollary}

\subsection{Directed Sparse Landmark Oracle, Roundtrip Bunch Barrier, and Doubling}

\begin{theorem}[Directed Sparse Bidirectional Landmark Oracle]\label{thm:dir-sparse-oracle}
For any sparse $\alpha$-asymmetric digraph ($m = \tO(n)$), integer $B \ge 1$, and $0 < \sigma \le 1/4$, there is a deterministic oracle with $\tO(n^{2-2\sigma/B})$ preprocessing time and space and $\tO(4^B n^{2\sigma})$ worst-case query time achieving multiplicative stretch
\[
  \lambda_B = 1 + \frac{1+\alpha}{2B}
\]
for $d_G(u,v)$, the roundtrip metric $D'(u,v) = (d_G(u,v)+d_G(v,u))/2$, and $\max\{d_G(u,v), d_G(v,u)\}$.
\end{theorem}

\begin{proof}
Replace each vertex $v \in V$ by a bidirected zero-weight path of incidence ports (one per incident incoming or outgoing arc), attaching each original arc at its corresponding ports. The expanded graph $G'$ has $M = O(m+n)$ ports, maximum in-degree and out-degree at most $3$, and strongly connected zero-weight components, so all port-to-port distances match original distances and $d_{G'}(y,x) \le \alpha d_{G'}(x,y)$ holds even on zero-distance pairs.

Set $L = \max\{1, \lfloor n^{2\sigma/B} \rfloor\}$. From every port $x$ in both $G'$ and $(G')^{\top}$, run $L$-truncated Dijkstra (breaking ties deterministically) to collect its $L$-nearest forward and backward settled prefixes ($2M$ sets total, taking $\tO(ML)$ time by bounded degree). Construct a deterministic greedy hitting set $Z$ of size $O((M/L)\log(2M))$ hitting all $2M$ prefixes ($\tO(ML)$ time). Run full Dijkstra in $G'$ and $(G')^{\top}$ from every $z \in Z$ to store $d(z, \cdot)$ and $d(\cdot, z)$ ($\tO(M^2/L)$ time and space). For each port $x$, store its nearest forward landmark $z_x^+$ with radius $f(x) = d(x, z_x^+)$, its nearest backward landmark $z_x^-$ with radius $g(x) = d(z_x^-, x)$, and exact distances inside both strict nearest-landmark balls $C^+(x), C^-(x)$ (each of size $\le L$). Total preprocessing time and space are $\tO(ML + M^2/L) = \tO(n^{2-2\sigma/B})$.

To answer a query $u \to v$, maintain forward distance labels from $u$ and backward distance labels to $v$ (initializing $u$ and $v$ at $0$). Execute $B$ forward rounds from $u$: for each frontier port $x$ with label $a_x$, (i) test the landmark candidate $a_x + f(x) + d(z_x^+, v)$, (ii) record every $y \in C^+(x)$ at label $a_x + d(x,y)$, and (iii) push every outgoing arc $yw$ leaving $C^+(x)$ into the next frontier at label $a_x + d(x,y) + w(yw)$. Symmetrically run $B$ backward rounds on $(G')^{\top}$ from $v$ (testing $d(u, z_x^-) + g(x) + a_x$ and expanding $C^-(x)$). Return the minimum over all landmark tests and all sums of forward and backward labels at common recorded ports. Because every strict ball has $\le L$ ports of out-degree $\le 3$, each round expands by at most $3L$, giving $\tO((4L)^B) = \tO(4^B n^{2\sigma})$ worst-case query time.

Every returned value is a valid walk length ($\ge d_G(u,v)$). Conversely, fix a simple shortest path $\pi^*$ from $u$ to $v$ of length $p = d_G(u,v)$. Inductively, if a forward frontier port $x \in \pi^*$ is reached exactly, either $v \in C^+(x)$ (recorded exactly) or the first edge of $\pi^*$ exiting $C^+(x)$ reaches the next frontier port on $\pi^*$ exactly while advancing by at least $f(x)$ (and recording all traversed vertices of $\pi^*$). Symmetrically, each backward round advances by at least $g(x')$. If forward and backward traversed portions overlap, a common port yields exact length $p$. Otherwise, the $2B$ traversed segments have total length $\le p$, so some tested frontier vertex $x$ satisfies $f(x) \le p/(2B)$ (or $g(x) \le p/(2B)$). In the forward case, the triangle inequality gives
\[
  a_x + f(x) + d(z_x^+, v) \le a_x + f(x) + d(z_x^+, x) + (p - a_x) \le p + (1+\alpha)f(x) \le \Bigl(1 + \frac{1+\alpha}{2B}\Bigr)p,
\]
and symmetrically for the backward case. Querying $v \to u$ independently yields the same stretch for $D'$ and $\max(d_G, d_G^{\top})$.
\end{proof}

\begin{theorem}[Negative-Triangle Barrier for Fast Exact Roundtrip Bunches]\label{thm:neg-tri-bunch}
For any fixed integer $k \ge 2$, constructing exact $k$-level Roditty--Thorup--Zwick bunches for the roundtrip metric $D' = (d_G + d_G^{\top})/2$ in $\tO_k((m+n)n^{1/k})$ time implies truly subcubic negative-triangle detection on polynomially bounded integer weights, even when $\alpha \le 4$.
\end{theorem}

\begin{proof}
In any exact $k$-level bunch hierarchy, the global minimum positive $D'(x,y)$ appears explicitly in some vertex's bunch or next-level pivot list. Given a tripartite negative-triangle instance on $I, J, L$ with weights $|w| \le W$, orient $I \to J \to L \to I$ with costs $10W + w$, and add a universal vertex bidirectionally linked to all vertices at cost $18W$. Every distance lies in $[9W, 36W]$ (so $\alpha \le 4$), and $\min_{x \neq y} 2D'(x,y)$ equals the shortest directed cycle weight: cycles through the universal vertex cost $\ge 36W$, and other simple cycles of length $\ge 6$ cost $\ge 54W$, so $\min_{x \neq y} 2D'(x,y) < 30W$ iff a negative triangle exists. Scanning the bunches in $\tO_k(n^{2+1/k})$ time refutes the subcubic Negative-Triangle conjecture~\cite{VW18}.
\end{proof}

\begin{proposition}[Directed vs.\ Undirected Doubling Dimension]\label{prop:dir-doubling}
If every forward (or backward) ball of radius $R$ in $(V, d_G)$ can be covered by $\le 2^\delta$ balls of radius $R/2$, then $\dim(h_H), \dim(D') \le \delta \lceil \log_2(2\alpha) \rceil$. Conversely, no uniform bound independent of $\alpha$ exists: even with constant simultaneous inward and outward doubling, the unit directed $n$-cycle makes $D'$ equilateral of side $n/2$, and a complete binary tree of height $h$ with alternating cheap ($1$) and expensive ($8^j$) orientations has constant inward/outward doubling ($\le 12$ half-balls) while $h_H$ is the unit binary tree of unbounded doubling dimension.
\end{proposition}

\subsection{Sublinear-in-$\alpha$ Bounds on Bounded-Range and Incidence Metrics}

Can we beat linear $\alpha$ in competitive ratio when $K \gg \alpha$ using $O(1)$ worst-case metric edits? We establish positive sublinear-in-$\alpha$ theorems on two natural families alongside sharp barriers.

\begin{theorem}[Sublinear-in-$\alpha$ Bounds]\label{thm:sublinear-alpha}
Let $G$ have asymmetry $\alpha \ge 1$ and peak population $K$:
\begin{enumerate}[leftmargin=1.5em,itemsep=1pt]
  \item \textbf{Two-Distance Incidence Metrics ($d \in \{1/\alpha, 1\}$):} For any integer $d \ge 1$, there is a deterministic polynomial-time algorithm maintaining a true out-arborescence of ratio $O_d(\min\{\alpha, K\}^{1/d})$ in $2^{O(d)}$ WC metric edits---in particular, \textbf{$O(\sqrt{\alpha})$ in $17$ WC metric edits} for arbitrarily large $K$.
  \item \textbf{General $[1, \alpha]$-Range Directed Metrics:} When all nonzero distances lie in $[1, \alpha]$, there is a deterministic algorithm achieving \textbf{$O(\sqrt{\alpha})$} (unrestricted time) and \textbf{$O(\alpha^{2/3})$} (\textbf{polynomial time}) in at most \textbf{$88$ WC metric edits}. More generally, whenever $\sum_{x \in A} \delta_x \le \beta P_r(A)$ and dyadic root-band optima sum to $\le \Lambda P_r(A)$, ratio $O(\sqrt{\min\{\beta,K\}\Lambda})$ holds in $O(1)$ WC metric edits.
\end{enumerate}
\end{theorem}

\begin{proof}
\emph{Part (1) (Two-Distance Incidence Metrics):} Let $P = P_r(A)$ and $k = |A|$. Every designated hub-to-client arc costs $1/\alpha$ and every other distinct pair costs $1$, so $P \ge \max\{1, k/\alpha\}$ (for $k \ge 1$) and $A$ can be covered by at most $P$ labels (each a designated hub neighborhood or a singleton). For $d=1$, direct root arcs achieve ratio $\min\{\alpha, K\}$. For $d \ge 2$, set $D = 4$, $b = \max\{16, \lceil \min\{\alpha, K\}^{1/d} \rceil\}$, and maintain levels $j = d-1, \dots, 1$ of group size $g_j = b^j$ with top input $A_{d-1} = A$. At level $j$, clients are either \emph{committed} to a level-$j$ group (served via its hub) or passed uncommitted into $A_{j-1}$; $A_0$ is served directly from $r$. Each level partitions $A_j$ into free clients, regular groups (formed on $g_j$ free neighbors of one hub, initially pending commitment), and dissolving groups (containing only committed members). Per external update, in descending order $i = d - j = 1, \dots, d-1$: (a) apply input removals/additions, dissolving any regular group whose size drops to $\le \lfloor g_j/4 \rfloor$ (returning its pending members to free); (b) release up to $r_i = 2(1+\sum_{h<i} u_h)$ members from dissolving groups back to free; (c) greedily form regular groups of size $g_j$ from free clients and commit up to $u_i = 1 + \sum_{h \le i} r_h$ pending members, passing uncommitted net changes to level $j-1$.

Level $j$ loses at most $e_i = 1 + \sum_{h<i} u_h$ inputs per update. At any boundary with pending commitments at level $j$, trace back $t = a + l$ external updates ($a$ insertions, $l$ deletions) to the last boundary with none (free pool $F$). Each step made $u_i$ commitments while adding at most $a + (u_i - 1)t$ uncommitted clients, so $|A_{j-1}| \le |F| - l$. Since at most $l$ members of $F$ died globally and every optimal label contains $< g_j$ members of $F$, $|F| \le g_j P + l$, giving $|A_{j-1}| \le g_j P$. For dissolving groups, trace back $t$ steps to the last boundary with none (input size $m_0$, total input departures $E \le e_i t$). Each step performed $2e_i$ releases, initial regular groups supply $\le m_0$ releases, and each later dissolved group required $\ge 3g_j/4$ disjoint departures to yield $\le g_j/4$ releases; hence $2e_i t \le m_0 + E/3 \implies e_i t \le 3m_0/5$ and $m = |A_j| \ge 2m_0/5$, bounding all surviving groups by $O(m/g_j)$. Since $k \le b^d P$ and $|A_j| \le g_{j+1} P$, every level costs $O(bP)$, direct service at $A_0$ costs $\le g_1 P = bP$, and all designated incidences cost $\le k/\alpha \le P$. Only external events, releases, and commitments change published arcs, costing $\le 2 + 4\sum_{i=1}^{d-1}(r_i + u_i)$ WC edits (and $2 + 3(2+3) = 17$ at $d=2$, since each release/commitment exchanges a direct arc and an incidence plus at most one opening).

\emph{Part (2) (General $[1,\alpha]$-Range Metrics and Dyadic Bands):} For a single budget $R > 0$ (with $\delta_x \le 2R$) and parameter $b \ge 1$, call a nonempty free subset $U$ \emph{feasible} if it admits a rooted tree of cost $\le |U|R/b$. Run the single-level regular/dissolving protocol on $A_R$: dissolve regular groups at size $\le g/4$, release up to $2$ dissolving members per band event, greedily form feasible groups (all initially waiting), and commit up to $3$ waiting members per event (publishing compressed occurrence trees for committed members and direct root arcs for uncommitted members). Tracing back $t$ events ($l$ deletions) to the last no-waiting boundary (free pool $F$) gives $|\text{uncommitted}| \le |F| - l$; the surviving old free clients admit no feasible subset, so their count is $\le b P_r(A_R)/R$. Tracing back to the last no-dissolving boundary gives $2t \le k_0 + t/3 \implies |A_R| \ge 2k_0/5$, bounding total regular and dissolving original sizes by $O(|A_R|)$ and group cost by $O(|A_R|R/b)$. Total band cost is $O(|A_R|R/b + b P_r(A_R))$ with at most $11$ toggles ($\le 44$ union / $88$ out-tree metric edits by Lemma~\ref{lem:witness-restrict}).

Summing over bands with $\sum_x R_x \le M P_r(A)$ and $\sum_R P_r(A_R) \le \Lambda P_r(A)$ and setting $b = \sqrt{M/\Lambda}$ gives $O(\sqrt{M\Lambda}\, P_r(A))$. For $[1,\alpha]$-range metrics, $R = \alpha$ gives a single band with $M = \alpha, \Lambda = 1$, yielding $O(\sqrt{\alpha})$. For \emph{polynomial time} on $[1,\alpha]$-range metrics, set $g = \lceil \alpha^{1/3} \rceil$ and define a feasible group to be $g$ free clients within forward distance $\alpha/g$ of a single center $v \in V$ (found in polynomial time by scanning all centers; its star plus root entry costs $\le 2\alpha$). Splitting a depth-first contour of length $2P_r(A)$ of an optimal out-tree into intervals of length $\alpha/g$ shows that all terminals in one interval share a common ancestor within forward distance $\alpha/g$, so $< g$ old free survivors occur per interval. Thus uncommitted direct service costs $O(\alpha g(1 + P_r(A)g/\alpha)) = O(g^2 P_r(A))$ and group cost is $O(k\alpha/g) = O(\alpha^{2/3} P_r(A))$, giving $O(\alpha^{2/3})$ in $\le 88$ WC metric edits.
\end{proof}

\subsection{Tightness Barriers for Bounded Asymmetry}

\begin{theorem}[Path, Tree-Route Branching, Portal, and Predictive Barriers]\label{thm:alpha-barriers}
The following unconditional obstructions hold:
\begin{enumerate}[leftmargin=1.5em,itemsep=1pt]
  \item \textbf{Exact $1+\alpha$ Path Supremum:} For every $\alpha \ge 1$, the supremum of the cheapest directed root-starting terminal path divided by $\ST_h(A \cup \{r\})$ (or $P_r(A)$) is exactly $1+\alpha$ (attained on a bidirected star with root center, $k$ leaves, outward weight $1$, inward weight $\alpha$).
  \item \textbf{Tree-Route Branching Barrier:} Any conversion from a dynamic undirected tree (changing by $2$ edges) to an arbitrary branching out-arborescence with $\le s$ directed edits, charged along supplied tree routes, has universal coefficient at least $\alpha + \frac{1}{1+\alpha}$ (on a path $0,\dots,N$ with forward weight $1$, backward weight $\alpha$, switching the single root link of weight $\alpha$ from $0$ to $N$). If output parents must be ancestors in the rooted input tree, no finite coefficient is possible.
  \item \textbf{Direct Portal-Forest Sensitivity:} Even on an underlying tree with a valid $(1+\delta)$-stretch portal cover of degree $P = O(\log n)$, a single insertion forces $\Omega(P)$ net edge changes in the exact pruned portal MSF (explaining why Corollary~\ref{cor:paper2-lift} requires Extension Lock at $(1+\alpha)(8+\eps)$ for $O_\eps(1)$ edits).
  \item \textbf{Single-Price Predictive Barrier:} Any deterministic insertion-only predictive cover at one price $p$ on general $\alpha$-asymmetric metrics with purchase bound $DpB$, extension cost $\le cp$, and price bound $pB \le R P_r(S)$ forces $DR = \Omega(\alpha)$ (via a two-distance incidence metric with $4\lceil\alpha\rceil^2$ hubs).
\end{enumerate}
\end{theorem}

\begin{proof}
\emph{Part (1):} Upper bound follows from Theorem~\ref{thm:euler-transfer} with $\rho = 1$. For the lower bound, take a bidirected star with root $r$ at the center, $k$ terminal leaves, outward edge lengths $1$, and inward edge lengths $\alpha$ (asymmetry $\alpha$). Both $h_H$ and $h_R$ give the unit star of weight $k$, and $P_r(A) = k$. Every directed path starting at $r$ and visiting all $k$ leaves pays $1$ to reach the first leaf and at least $1+\alpha$ between consecutive first visits (intermediate Steiner visits cannot reduce distances), costing $\ge 1 + (k-1)(1+\alpha)$; letting $k \to \infty$ gives $1+\alpha$.

\emph{Part (2):} On vertices $r, 0, \dots, N$, put path arcs $i \to i+1$ of weight $1$, reverse arcs $i+1 \to i$ of weight $\alpha$, and symmetric links of weight $\alpha$ between $r$ and both endpoints $0, N$ (for $N > 2\alpha$, all edge weights equal ambient distances and asymmetry is $\alpha$). Supply first the tree with root link $r$--$0$ and then the tree with root link $r$--$N$ ($2$ edge edits; both undirected weights are $N + \alpha$). Let $b$ count non-root-tail backward arcs in the first output. Reaching $N$ initially requires $\ge N$ forward units, so initial cost is $\ge N + \alpha b$. Reaching $0$ finally requires $\ge N$ backward units ($\alpha N$), while at least $N + 1 - b - s$ surviving arcs were initially forward or root arcs and each still contributes $\ge 1$ additional unit (either a forward edge or the root link), giving final cost $\ge \alpha N + N + 1 - b - s$. Balancing $\max\{N+\alpha b,\; (\alpha+1)N + 1 - b - s\} / (N+\alpha)$ as $N \to \infty$ yields $\alpha + \frac{1}{1+\alpha}$. If every output parent must be an ancestor in the rooted input tree, then $b = 0$ and every non-root-tail arc becomes illegal after the switch, forcing all but $s$ initial arcs to have root tail and quadratic total route cost $\Omega(N^2)$.

\emph{Part (3):} Fix $m \ge 3$ on a symmetric tree with center $x$, $m$ unit leaves $y_i$, points $p_i$ at distance $1/4$ from $x$ along each arm, a pendant $z$ at distance $\delta \in (0, 1/4)$ from $x$, and $2^m$ inactive unit leaves at $x$. Assign portal sets $\mathcal{P}(y_i) = \{y_i, p_i, z\}$, $\mathcal{P}(x) = \{x, p_1, \dots, p_m\}$, and let all other vertices see all core vertices plus themselves ($P = O(m) = O(\log n)$, stretch $1+\delta$). Initially only $\{y_1, \dots, y_m\}$ are active, forcing all $m$ spokes $y_i z$ in the pruned portal MSF. Inserting $x$ activates all $2m$ spokes through $p_1, \dots, p_m$ (all of length $\le 3/4 < 1+\delta$), which Kruskal selects before any $z$-spoke, changing $\Omega(m) = \Omega(P)$ net edges.

\emph{Part (4):} Pick dyadic $p \in \bigl(\frac{1}{8(D+c+1)}, \frac{1}{4(D+c+1)}\bigr]$ and $B = \lceil \alpha \rceil$ on a two-distance incidence metric ($1/\alpha$ for designated hub-to-client arcs, $1$ for all others) with $4B^2$ hubs and $2B$ client copies per nonempty hub subset. Before each of the first $B$ admissions, total purchased cost $\le DpB < B/4$ reaches $< B$ hubs; remove all currently reached hubs from the candidate pool ($< B^2$ removed across $B$ steps) and present a fresh unreached client adjacent to the remaining pool. Since $cp < 1/4 < 1$, no extension reaches it, while a surviving common hub gives $P_r(S) \le 1 + B/\alpha \le 2$, forcing $R \ge pB/2 = \Omega(\alpha/(D+c+1))$.
\end{proof}

\section{Bounded-Treewidth Digraphs and One-Shot Physical Materialization}\label{sec:tw-mat}

\subsection{Exact-Cost Bounded-Treewidth Dynamic DST}

When the underlying simple undirected graph of $G$ has treewidth $\tau$, we maintain the \emph{exact} optimal DST cost and an explicit physical witness in $O(f(\tau)\log(2n))$ worst-case time per terminal toggle, even with unrestricted asymmetry $\alpha = \infty$.

\begin{theorem}[Exact-Cost Bounded-Treewidth DST]\label{thm:treewidth}
Given a tree decomposition of the underlying simple graph of $G$ of width $\tau$ with $O(n)$ bags, let $f(\tau) = 2^{O((\tau+1)\log(\tau+2))}$. There is a deterministic data structure using $O(f(\tau)\,n)$ retained space (after discarding dominated parallel arcs) that supports terminal insertions and deletions in $O(f(\tau)\log(2n))$ worst-case time, answers exact optimal cost queries (including infeasibility) in $O(1)$ time, and outputs an optimal physical out-arborescence of $s$ arcs in $O(1 + s\log(2n))$ time.
\end{theorem}

\begin{proof}
Apply Bodlaender's balancing theorem~\cite{CT07} to obtain a binary tree decomposition of width at most $3\tau + 2$ and height $O(\log(2n))$. Insert the root $r$ into every bag, pad leaves and the top bag to $\{r\}$, and normalize each parent-child transition into single-vertex forget/introduce steps and identical-bag joins. Assign each remaining directed arc to one original bag containing both endpoints (inserting one unary arc-introduction node there). By connectedness of bag occurrences, each non-root vertex $v$ has a unique highest forget node, where its live terminal bit is tested.

At each bag $B$, the dynamic-programming table stores the minimum cost of a partial undirected forest of selected directed arcs (with antiparallel arcs treated as parallel edges) over the subtree below $B$, indexed by: (i) the selected boundary subset $X \subseteq B$ (with $r \in X$), (ii) the partition $\pi$ of $X$ into connected components (every component must intersect $X$), and (iii) in-degrees in $\{0,1\}$ on $X$ (with in-degree $0$ at $r$), subject to every forgotten selected vertex having in-degree $1$ and every forgotten live terminal being selected:
\begin{itemize}[leftmargin=1.5em,itemsep=1pt]
  \item \textbf{Leaf / Introduce vertex:} A leaf holds the singleton root state of cost $0$. Introducing $v$ either omits $v$ or adds $\{v\}$ as a singleton block of in-degree $0$.
  \item \textbf{Introduce arc $uv$:} Either skip $uv$, or take $uv$ when $u, v \in X$ lie in distinct blocks of $\pi$ and $v \neq r$ has in-degree $0$ (merging their blocks, setting $v$'s in-degree to $1$, and adding $w(uv)$).
  \item \textbf{Forget vertex $v$:} An omitted $v$ requires $v \notin A$; a selected $v$ requires in-degree $1$ and that its block in $\pi$ retains another vertex in $B \setminus \{v\}$.
  \item \textbf{Join:} Combine two child states with identical $X$, summing in-degrees (subject to $\le 1$ and $0$ at $r$) and taking the equivalence closure $\pi$ of $\pi_1$ and $\pi_2$, accepting iff $|\pi_1| + |\pi_2| = |X| + |\pi|$. Since the two child forests share precisely $X$ and no processed arcs, their union has $v_1 + v_2 - |X|$ vertices, $v_1 + v_2 - |\pi_1| - |\pi_2|$ edges, and $|\pi|$ components, so this equality characterizes acyclicity exactly.
\end{itemize}
At the top bag $\{r\}$, every selected non-root vertex has in-degree $1$ and the graph is acyclic, so following parent arcs reaches $r$; conversely, any optimal out-arborescence induces a valid state sequence. For bag size $b' \le 3\tau + 4$, there are at most $3^{b'}(b')^{b'}$ states per bag, so each node update takes $O(f(\tau))$ time. Toggling a terminal bit recomputes only its unique forget node and its $O(\log(2n))$ ancestors. Storing deterministic backpointers and selected-arc counts per table entry lets us traverse only nonempty arc subtrees to report an optimal $s$-arc out-arborescence in $O(1 + s\log(2n))$ time.
\end{proof}

\begin{barrier}[Group Steiner Hardness for $\poly(\tau, \log n)$ Time]\label{bar:tw-poly}
Under uniform polynomial preprocessing, no dynamic algorithm can achieve $\poly(\tau, \log n)$ update time and polynomial query time for exact-cost, $O(1)$-, or $O(\log(2K))$-approximate DST on arbitrary treewidth $\tau$ (unless $\mathrm{NP} \subseteq \mathrm{ZPTIME}(n^{\polylog\, n})$): taking the trivial single-bag decomposition of width $\tau = n$ and inserting terminals would yield a polynomial-time static $O(\log(2K))$-approximation for DST, contradicting the Halperin--Krauthgamer Group Steiner hardness theorem~\cite{HK03} (by orienting a Group Steiner tree away from its root and attaching one zero-cost sink per group).
\end{barrier}

\subsection{One-Shot Physical Subgraph Materialization}

In~\cite{MBSK26graph}, Mehlhorn's undirected Voronoi algorithm~\cite{KMB81} materializes a physical subgraph of weight $\le w(R)$ from any metric tree $R$ in $O(m + n\log n)$ time without preprocessing. In directed graphs, we establish a sharp tractability map for three distinct tasks on a directed metric out-tree or simple cycle $R$ (given only its arc endpoints $V(R)$ and budget $w(R) = \sum_{uv \in R} d_G(u,v)$): (1) \emph{feasible materialization} (returning any physical out-tree or SCSS spanning $V(R)$ of weight $\le w(R)$), (2) \emph{literal expansion} (union of one shortest path per pair in $R$), and (3) \emph{exact evaluation} (computing $w(R)$).

\begin{theorem}[Linear-Time Materialization With $O(n^2)$ Precomputed Pointers]\label{thm:mat-preproc}
After $O(n(m + n\log(2n)))$ preprocessing storing consistent shortest-path predecessor and successor pointers for all reachable pairs ($O(n^2)$ space), feasible materialization takes $O(n + |R|)$ time and extra space for both directed metric out-trees and simple directed metric cycles.
\end{theorem}

\begin{proof}
Fix canonical consistent shortest paths by running all-source Dijkstra on lexicographic $(\text{length}, \text{hop count})$ and choosing the minimum-ID tight predecessor. For an out-tree $R$, mark only $r$ and process arcs $uv \in R$ in parent-before-child order: walk backward from $v$ using source-$u$ predecessors until hitting a marked vertex, adding the suffix and marking newly visited vertices. Each step charges a newly marked vertex ($O(n+|R|)$ total), and the retained arcs are a subset of the canonical path union. For a cycle $R$, pick any $z \in V(R)$: run the forward pass omitting the arc entering $z$, and independently run the reverse pass in $G^{\top}$ omitting the arc leaving $z$ using the \emph{same} canonical successor pointers. Because overlapping metric pairs use identical canonical paths in both passes, their union has total weight $\le w(R)$; restricting to the strong component of $z$ via two linear searches preserves all vertices of $V(R)$.
\end{proof}

Without $O(n^2)$ preprocessing, we obtain exact near-linear one-shot feasible materialization on four broad digraph classes, contrasted with directed Voronoi failure and a Negative-Triangle barrier for exact evaluation and literal expansion.

\begin{theorem}[One-Shot Feasible Materialization Without Preprocessing]\label{thm:one-shot-mat}
Given $G=(V,E,w)$ and the endpoints of a finite-distance metric out-tree or cycle $R$ on terminal set $T = V(R)$, feasible materialization of weight $\le w(R)$ can be computed in linear working space (no preprocessing) in:
\begin{enumerate}[leftmargin=1.5em,itemsep=1pt]
  \item \textbf{SCC Parameterization (Out-Trees):} $O\bigl((1+b)(m + n\log(2n))\bigr)$ time, where $b = \max_C |T \cap C|$ is the maximum number of terminals in any physical strongly connected component $C$. In particular, \textbf{$O(m+n)$ linear time on DAGs} ($b=1$).
  \item \textbf{Symmetric-Distance Digraphs (Out-Trees):} $\tO(m+n)$ time whenever all relevant distances are finite and symmetric (even if individual physical arcs lack equal-cost reverses). More generally, if every physical arc $xy$ has a physical reverse of cost $\le a \cdot w(xy)$, weight $\le a\, w(R)$ is achieved in $\tO(m+n)$ time.
  \item \textbf{Feedback Vertex Set Parameterization (Both Out-Trees and Cycles):} $O\bigl((1+|F|)(m+n\log(2n)) + p(m+n)\bigr)$ time (even for \emph{literal} expansion), given a vertex set $F$ whose deletion leaves a DAG in a topological order where at most $p$ forward pairs of $R$ outside $F$ span any single rank.
\end{enumerate}
\end{theorem}

\begin{proof}
\emph{Part (1) (SCC Parameterization):} Compute the physical SCCs and process their condensation in topological order. For any pair $uv \in R$ internal to an SCC $C$, shortest paths cannot leave and re-enter $C$; group internal requests by tail and run Dijkstra inside $C$ from each distinct tail in $T \cap C$ ($\le b$ searches per SCC), tracing requested paths backward with per-search visited flags. For cross-component pairs $uv \in R$ entering $v \in C$, replace $d_G(u,v)$ by a shortest path to $v$ from \emph{any} terminal in a strictly earlier SCC (which exists and costs $\le d_G(u,v)$). Maintain tentative distances seeded by incoming inter-component arcs from processed SCCs. Inside $C$: (i) run one multi-source Dijkstra from these incoming seeds alone (storing predecessors in a \emph{pre-source} copy of $C$); (ii) add all $T \cap C$ as zero-distance sources alongside the seeds and run a second multi-source Dijkstra (storing predecessors in a \emph{post-source} copy of $C$), then relax outgoing inter-component arcs into later SCCs (pointing each seed to the post-source copy of its predecessor). Tracing all requested cross-component heads backward across the two copies is acyclic and visits each copy at most once. By induction on the topological order, every cross-component head is reached from an earlier terminal and internal paths reach the remaining terminals in $C$; taking a rooted discovery tree of the marked arc union costs $\le w(R)$ in $O((1+b)(m + n\log(2n)))$ time. On a DAG, every SCC is a singleton ($b=1$), no internal pairs exist, and both passes reduce to $O(m+n)$ scalar scans.

\emph{Part (2) (Symmetric-Distance Digraphs):} Contract all SCCs of zero-length arcs (by symmetry, every zero-length arc lies inside one zero-SCC). Between distinct adjacent zero-SCCs, form an undirected edge of weight equal to the larger of the two minimum directional arc lengths (storing both witnessing directed arcs; under the $a$-bounded physical-reverse hypothesis, this edge costs $\le a$ times the original arc length). Call a quotient pair \emph{indecomposable} if no third component achieves equality in the triangle inequality: any shortest path between an indecomposable pair must be a single direct arc in both directions by symmetry, so the undirected edge equals the exact quotient distance; induction on the finite set of positive distances shows the undirected quotient graph realizes exact distances (resp.\ within factor $a$). Run Mehlhorn's undirected Voronoi MST algorithm~\cite{KMB81} on the quotient terminals in $\tO(m+n)$ time (whose MST weight is $\le$ the undirected weight of $R \le w(R)$, resp.\ $\le a\,w(R)$), expand selected edges through the Voronoi forest with visited flags, orient a discovery tree from $r$ via the stored directional witnesses, and route inside each used zero-SCC using zero-weight arcs.

\emph{Part (3) (Feedback Vertex Set Parameterization):} For each $f \in F$, run forward and reverse Dijkstra in $G$ and evaluate $\min_{f \in F}(d_G(x,f) + d_G(f,y))$ for all $\le n$ pairs $xy \in R$ in $O((1+|F|)(m+n\log(2n)))$ total time. Every pair $xy \in R$ avoiding $F$ must have $x$ preceding $y$ in the topological order of $G \setminus F$, and any $F$-avoiding path lies inside the closed rank interval $[x, y]$; running a restricted DAG sweep over $[x,y]$ for each such pair scans each vertex and outgoing list at most $p$ times ($O(p(m+n))$ total time). Using lexicographic $(\text{length}, \text{hop count})$ throughout ensures winning concatenations are simple; re-running restricted sweeps for winning $F$-avoiding pairs and tracing winning $F$-through pairs in each $f$'s two search forests (stopping at already-traced vertices) recovers both literal shortest-path unions and feasible out-trees/cycles in linear space.
\end{proof}

\begin{example}[Failure of Directed Voronoi and Shortest-Path Trees]\label{ex:voronoi-fail}
On the bidirected path $r \to x \to v$ with forward arcs of cost $2$ and reverse arcs of cost $1$ ($\alpha = 2$) and terminals $T = \{r, v\}$, the nearest terminal reaching $x$ is $f(x) = v$ and the nearest terminal reachable from $x$ is $g(x) = r$. Every directed Voronoi candidate $f(a) \to g(b)$ across physical arcs $ab$ (and $f(y) \to g(y)$ at vertices) produces only loops and $v \to r$, losing reachability from $r$ to $v$ completely. Similarly, taking the root shortest-path tree fails by factor $2$ on a symmetric spider ($rh$ and $rx_i$ of length $2$, $hx_i$ of length $1$), and taking outward plus inward shortest-path trees on a ring with a hub fails by factor $4$ for cycles.
\end{example}

\begin{theorem}[Negative-Triangle Barrier for One-Shot Evaluation and Literal Expansion]\label{thm:mat-neg-tri}
Under the Negative-Triangle conjecture~\cite{VW18}, there is no $O(m + n\log n)$ one-shot algorithm (without preprocessing) for exact evaluation of $w(R)$ or literal shortest-path expansion of $R$, even when $G$ is a sparse positively weighted digraph and $R$ is a simple path or cycle.
\end{theorem}

\begin{proof}
Given three $p \times p$ integer matrices $A, B, C$ with entries in $[-W, W]$ ($W \ge 1$), set $L_0 = 20W$. Create row, middle, and column vertices $u_i, z_\ell, v_j$ with arcs $u_i \to z_\ell$ of weight $L_0 + 2A_{i\ell}$ and $z_\ell \to v_j$ of weight $L_0 + 2B_{\ell j}$. For each pair $(i,j)$, create $s_{ij}, t_{ij}$ with arcs $s_{ij} \to u_i$ ($1$), $v_j \to t_{ij}$ ($1$), and $s_{ij} \to t_{ij}$ of weight $b_{ij} = 2 + 2L_0 - 2C_{ji} - 1$. Order pairs cyclically and add unit connectors $t_{ij} \to s_{\mathrm{next}}$. Let $R$ be the alternating metric cycle (or path omitting the last connector) through all $s_{ij}, t_{ij}$. Any route from $s_{ij}$ to a wrong $t_{i'j'}$ uses $\ge 2$ segments of cost $\ge 2 + 2L_0 - 4W > b_{ij}$, so
\[
  d_G(s_{ij}, t_{ij}) = \min\bigl\{b_{ij},\; 2 + 2L_0 + 2\min_\ell (A_{i\ell} + B_{\ell j})\bigr\}.
\]
The second term wins strictly (no ties by parity) iff $(i,j)$ participates in a negative triangle $A_{i\ell} + B_{\ell j} + C_{ji} < 0$. Thus $w(R)$ falls below $\sum b_{ij} + p^2$ (and some direct arc $s_{ij} \to t_{ij}$ is omitted from the literal expansion) iff a negative triangle exists. Since $n, m = \Theta(p^2)$, an $O(m + n\log n)$ algorithm solves negative triangle in $\tO(p^2)$ time. (Notably, \emph{feasible} materialization escapes this reduction by routing all rows through a single middle vertex $z_1$ to all columns at cost $O(p^2 + pW) \ll p^2 W$.)
\end{proof}

\section{Tight Recourse Lower Bounds, Fine-Grained Barriers, and Open Problems}\label{sec:barriers}

\subsection{Unconditional Recourse Lower Bounds and the Two-Edit Insertion Bound}

\begin{theorem}[Population-Dependent and Vertex-Count Insertion Lower Bounds]\label{thm:recourse-lb}
Fix any integer budget $s \ge 2$ and let $d_{\mathrm{sub}} := \max(1, s-2)$ (for arbitrary subgraphs) and $d_{\mathrm{tree}} := \max(1, \lfloor (s-1)/2 \rfloor)$ (for out-arborescences). Even with unrestricted computation, on unit-opening zero-incidence two-hop spiders against an adaptive adversary (with optimum $1$ at every nonempty prefix):
\begin{enumerate}[leftmargin=1.5em,itemsep=1pt]
  \item \textbf{Tight Prefix-Amortized Bound in Peak Population $K$:} Prefix-amortized insertions force worst-prefix ratio $\Omega_s(K^{1/d})$ ($d \in \{d_{\mathrm{sub}}, d_{\mathrm{tree}}\}$). On nested arrival neighborhoods, a hierarchical $B$-ary carry algorithm matches both exponents \emph{exactly}: $\Theta_s(K^{1/(s-2)})$ (subgraphs) and $\Theta_s(K^{1/\lfloor(s-1)/2\rfloor})$ (out-arborescences) for $s \ge 3$. For bursts of size $b$ with effective budget $\sigma = s/b \ge 2$, the same proof yields $\Omega_\sigma(\lfloor K/b \rfloor^{1/d})$ (matching Theorem~\ref{thm:spider-pa-K} up to constants in the exponent).
  \item \textbf{PA Vertex-Count Bound:} On $n$-vertex spiders, PA insertions force
  \[
    \Omega_s\!\left(\left(\frac{\log^2 n}{\log\log n}\right)^{1/d}\right),
  \]
  ruling out $O(\log n)$ and $O(\log n \log\log n)$ at $s \in \{2,3\}$ (both models) and $s = 4$ (trees).
  \item \textbf{WC Vertex-Count Bound:} For \emph{every} fixed WC budget $s \ge 2$, insertions force $\Omega_s(\log n)$ even for arbitrary subgraphs (ruling out any $O_s((\log n)^{c/s})$ WC family).
\end{enumerate}
\end{theorem}

\begin{proof}
\emph{Counting Lemma (shared by Parts 1 and 2):} Suppose an adversary issues $L = B^d$ arrivals such that all arrivals share a common hub (optimum $1$) and each new arrival excludes every hub ever displayed (having any incoming arc) in any earlier output. Let $R$ be the maximum number of open hubs at any output. Partition the arrival timeline into aligned nested blocks of sizes $1, B, \dots, B^d$. For each client and containing block, pick one serving hub at the block's final output, charging that incidence if its hub differs from all choices for that client at strict ancestor endpoints. The top block charges all $L$ clients. For any parent block, the union of hubs displayed at its endpoint and all strict ancestor endpoints has size $\le dR$. Because once a hub is displayed it is excluded from all later arrivals, each such hub can serve new arrivals at the endpoint of at most \emph{one} child block of this parent. Hence at most $dR$ children lose charges, yielding at least
\[
  Q = L\Bigl[1 + d\Bigl(1 - \frac{dR}{B}\Bigr)\Bigr]
\]
distinct incidence additions ever present. Every arrival requires a fresh opening ($\ge L$ opening additions and $\ge L - R$ opening removals), and an out-arborescence removes at least $Q - L$ counted incidences by in-degree $1$. Thus with $\lambda = 1$ (subgraph) or $\lambda = 2$ (tree),
\[
  s \ge 3 + \lambda d - \Bigl(\frac{\lambda d^2}{B} + \frac{1}{L}\Bigr) R.
\]
Since $3 + \lambda d > s$, we obtain $R = \Omega_s(B) = \Omega_s(L^{1/d})$.

For~(1), index hubs by leaves of a complete $(sL+1)$-ary tree of height $L$ and descend into a child with no displayed hub at each step (for bursts, take $b$ disjoint copies sharing $r$). For~(2), combine this with the bit-subset adversary of~\cite{AAABN09}: take a complete $r$-ary tree of height $p = \lceil 8(s+1)L/r \rceil + 2$ with $r = \lceil \sqrt{L\ln(2L)} \rceil$, giving every internal node $L$ copies of each nonempty subset of its children. At each node, while $\ge r/2$ children have no marked (displayed) leaves, request a fresh copy of the unmarked children; otherwise descend into a minimum-mark child of the previous subset (discarding $\ge r/4$ marks forever, so $\le 4sL/r$ descents occur). The vertex count satisfies $\ln n = O_s(\sqrt{L\ln(2L)})$, inverting to $L = \Theta_s(\log^2 n / \log\log n)$.

For~(3), set $b = 4s + 2$ and take a complete $b$-ary tree of height $h$ (leaves = hubs). At depth $i < h$, issue a batch of $q_i = b^{h-1-i}$ distinct clients from a pool of $sT + q_i + 1$ clients ($T = \sum_{j=0}^{h-1} q_j$) having no prior displayed incidence. At the batch endpoint, at most $s q_i$ incidences into the batch exist, so some child subtree contains the tails of $\le s q_i / b$ of them; descend to that child. All subsequent WC edits total $\le s \sum_{j > i} q_j \le s q_i / (b-1)$. Since $s/b + s/(b-1) < 1$, at least one client in batch $i$ cannot be served from the chosen child subtree at the final step, forcing an open hub in the disjoint difference between the current and child subtrees at every depth $i = 0, \dots, h-1$. Thus final cost is $\ge h = \Omega_s(\log n)$ against optimum $1$.
\end{proof}

\begin{theorem}[Two-Edit Insertions-Only Upper Bound on All Weighted Spiders]\label{thm:two-edit-ins}
With unrestricted computation, every weighted two-hop spider admits a deterministic adaptive insertions-only algorithm achieving ratio $O(\log^2(2n))$ in \textbf{$2$ worst-case physical edits} per arrival (ruling out any $\poly(n)$ insertion lower bound and matching Theorem~\ref{thm:recourse-lb}(2) at $s=2$ up to $O(\log\log n)$).
\end{theorem}

\begin{proof}
Handle zero-singleton clients for free. Track the exact current optimum by enumeration, starting a new phase with budget $W$ whenever an arrival would raise optimum above $2W$ (retaining earlier assignments; phase budgets double and sum to $\le 2 P_r(A)$). Within a phase, restrict to the $m \le n$ hubs with $w_h \le 2W$, setting $x_h = 0$ (or $1$ if $w_h = 0$). On each arrival $i$, raise a local price $y$ from $0$ (making $h$ eligible when $a_{hi} \le y$), growing eligible paid variables at $dx_h/dy = (x_h + 1/m)/w_h$ until eligible mass reaches $1$ at $y = y_i$. Integration gives $\sum_{i \sim h}(y_i - a_{hi})_+ \le w_h \ln(m+1)$, whence $\sum_i y_i \le 2W c$ and $\sum_h w_h x_h \le 4W c$ where $c = \max(1, \ln(m+1))$.

List all $L \le n^2$ nonempty allowed neighborhood prefixes by incidence threshold, set $\beta = \ln(2L+2)$ and $Z = 16\beta W c$, and maintain a virtual selected set $S$ (initially free hubs). Processing each coordinate increment $\Delta$ at $h$ sequentially, choose whether to add $h$ to $S$ to minimize $\sum_{R : R \cap S = \emptyset} \exp(\beta(x(R)-1)) + w(S)/Z$. Comparing against adding $h$ with probability $1 - e^{-\beta\Delta}$ keeps this potential below $3/4$ throughout the phase, certifying that every unit-mass range is hit and $w(S) \le Z$. Assign the arriving client to one selected eligible hub ($1$ incidence addition + at most $1$ opening addition = $2$ WC edits).
\end{proof}

\begin{theorem}[Strict Mixed vs.\ Insertions-Only Separation]\label{thm:mixed-sep}
On a fixed $n$-vertex weighted spider, mixed updates (and free-start deletions) force competitive ratio $\Omega(\sqrt{n})$ at \textbf{$s \le 5$ WC exact-assignment physical arc edits} and at \textbf{$s \le 3$ WC subgraph physical arc edits}---strictly separating mixed updates from Theorem~\ref{thm:two-edit-ins} (and narrowing the exact WC phase transition against Theorem~\ref{thm:spider-const-wc} to $s \in \{6,7,8\}$ for exact assignments and $s \in \{4,5,6\}$ for arbitrary weighted subgraphs).
\end{theorem}

\begin{proof}
Take $N$ clients ($n = 2N+2$) with common hub of opening $W = \sqrt{N}$ and private paths of cost $1$ (so $P_r(A) = \min(|A|, W)$).

\emph{Exact assignments ($s \le 5$):} Put cost $1$ on each private opening and $0$ on all incidences. If all $N$ clients are initially private, ratio is $\sqrt{N}$. Otherwise delete a private client whenever one exists. Whenever $|A| \ge 3$ before a deletion, eliminating the final common user requires either $2$ (private deletion) $+ 3$ (privatize survivor) $+ 1$ (close common hub) $= 6$ edits, or $1 + 2\cdot 3 + 1 = 8$ edits if all were common. Thus a common client survives at $|A| = 2$, forcing cost $\ge W$ against optimum $2$.

\emph{Arbitrary weighted subgraphs ($s \le 3$):} Put cost $1/2$ on each private arc and $1/N^2$ on each common incidence (so clearing to empty forces removing all arcs). Delete a live client with a complete displayed private path whenever one exists. If there is a last positive boundary (size $k$) with no complete private path, clearing requires removing all $k$ common incidences, the common opening, and (for the final $k-1$ deletions) at least $1$ private addition and $2$ private removals per client, giving $3k \ge k + 1 + 3(k-1) \implies k \le 2$, forcing ratio $\ge W/2$ at that boundary. Otherwise every client is deleted with both private arcs; if $b$ private arcs were initially displayed, $3N \ge 4N - b \implies b \ge N$, forcing initial cost $\ge N/2$ against $W + 1/N$.
\end{proof}

\begin{theorem}[Finite-Asymmetry Metric Recourse Lower Bound]\label{thm:asym-recourse-lb}
In the complete directed metric model with asymmetry $\alpha \ge 1$, peak population $K$, and vertex cap $n$, prefix-amortized insertions with $s$ metric-arc edits per update force competitive ratio
\[
  \Omega_s\!\left(\min\left\{\alpha,\; K,\; \frac{\log^2 n}{\log\log n}\right\}^{1/d_0}\right), \qquad d_0 = \begin{cases} \max(1, s-1) & \text{(subgraphs)}, \\ \lceil s/2 \rceil & \text{(out-arborescences)}. \end{cases}
\]
\end{theorem}

\begin{proof}
Apply the $r$-ary subset index of Theorem~\ref{thm:recourse-lb}(2) with $L = B^{d_0} \le \min\{\alpha, K, c_s \log^2 n / \log\log n\}$, setting designated hub-to-client distances to $1/\alpha$ and all other distinct pair distances to $1$ (no two cheap arcs concatenate, giving a valid metric of asymmetry $\alpha$ with $P_r(A_t) \le 1 + L/\alpha \le 2$). Let $R$ be the maximum number of unit arcs in any output. In a discovery tree at each output, label each client served by a designated arc by its hub and every other client privately by its head ($\le R$ labels total). The aligned-block counting lemma yields $Q = L[1 + d_0(1 - d_0 R/B)]$ distinct arc additions, plus at least $L - R$ unit arc removals (as each arrival witnesses a distinct unit arc entering either a fresh hub or its own head). Combining $sL \ge Q + L - R$ (subgraphs) and $sL \ge 2Q - L$ (trees) gives $R = \Omega_s(B)$.
\end{proof}

\subsection{Fine-Grained Update-Time Barriers}

All conditional lower bounds below exclude \emph{simultaneous amortized} update and one-sided value-query time (after polynomial preprocessing) for single terminal toggles.

\begin{theorem}[OMv Factor-$2$ Barrier and Symmetric-SCSS Hardness]\label{thm:omv-barriers}
Assume the OMv conjecture~\cite{HKNS15}.
\begin{enumerate}[leftmargin=1.5em,itemsep=1pt]
  \item \textbf{Depth-$2$ DAGs (Factor $< 2$):} No algorithm with polynomial preprocessing can maintain a $(2-\eps)$-approximate DST cost in simultaneous $O(n^{1-\delta})$ amortized update and query time ($\delta > 0$). (By subadditivity $P_r(\bigcup_i A_i) \le \sum_i P_r(A_i)$, any separable OMv encoding where each coordinate has a low completion hits a gap ceiling of $2$.)
  \item \textbf{Symmetric ($\alpha = 1$) SCSS and DST:} For every fixed $0 < \beta \le 1$ and $\gamma > 0$, no algorithm with polynomial preprocessing can maintain a $(1 + \frac{1}{4n^\beta})$-approximate SCSS or DST cost in simultaneous $O(n^{\beta-\gamma})$ amortized time on symmetric $\{1,2\}$-metrics with $O(n^\beta)$ active terminals. In particular, exact value or additive error $< 1$ requires $\Omega(n^{1-o(1)})$ simultaneous time.
\end{enumerate}
\end{theorem}

\begin{proof}
\emph{Part (1):} For a $q \times q$ Boolean matrix $M$, create row hubs $h_i$, a fallback hub $f$ (all root arcs cost $1$), column terminals $x_j$, and selector terminals $y_i$. Add free arcs $f \to x_j$, $h_i \to y_i$, and $h_i \to x_j$ iff $M_{ij} = 0$ ($n = 3q+2$). For each online vector $v$, activate $\{x_j : v_j = 1\}$, then insert, query, and delete each $y_i$. The forced hub $h_i$ covers all active columns iff $(Mv)_i = 0$ (cost $1$), else $f$ must also open (cost $2$). Thus $O(q^2)$ updates/queries solve OMv, ruling out $O(n^{1-\delta})$ time.

\emph{Part (2):} Given a $b \times l$ Boolean block ($l = \lfloor b^\beta \rfloor$, $n = b+l+1$), assign distance $1$ to all column-column and anchor-column pairs, distance $1$ to row-column pair $(i,j)$ iff $M_{ij} = 1$ (else $2$), distance $2$ to row-row pairs, and distance $1$ (SCSS) or $2$ (DST) to anchor-row pairs. Activating anchor $r$, the $k \ge 1$ active columns, and row $i$ yields SCSS cost $k+2$ iff $(Mv)_i = 1$ (a unit cycle $r \to i \to \text{neighboring column} \to \dots \to r$) and $\ge k+3$ otherwise (since $i$ has only one unit neighbor $r$), and DST cost $k+1$ vs.\ $k+2$. Partitioning an $M \times M$ OMv matrix into $O(M^2/(bl))$ blocks with $b = \lfloor M^\theta \rfloor$ ($\theta < 1/(2C_0)$) yields total time $O(M^2 b^{C_0} + M^3 b^{-\gamma}) = O(M^{3-\Omega(1)})$, refuting OMv.
\end{proof}

\begin{theorem}[Subpolynomial SETH Hardness on Depth-$2$ DAGs and SCSS]\label{thm:seth-subpoly}
Assume deterministic SETH (specifically the asymmetric gap-containment consequence of~\cite[Lemma~15]{AAGPS19}). For every fixed $0 < \eta < 1$ and $\gamma > 0$, no algorithm with polynomial preprocessing can maintain a $2^{(\log_2 n)^{1-\eta}}$-approximate DST or SCSS cost in simultaneous $O(n^{1-\gamma})$ (or $O(m^{1-\gamma})$) amortized update and query time on depth-$2$ DAGs (and even at finite asymmetry $\alpha \ge \exp((\ln n)^\beta)$ for any fixed $\beta > 1 - \eta$).
\end{theorem}

\begin{proof}
By~\cite[Lemma~15]{AAGPS19}, for $M$ query sets $B$, $M^a$ dictionary sets $S$ ($0 < a \le 1$), universe $U$ with $U^{\omega(1)} < M < 2^{o(U)}$, and $2 \le t = (U/\log M)^{o(1)}$, distinguishing whether some $B \subseteq S$ from no $B$ being coverable by $t$ sets requires $M^{1+a-o(1)}$ time under SETH. Set $U = \lceil 2^{(\log_2 M)^{1-\eta/2}} \rceil$ and $t = \lceil 2^{3(\log_2 M)^{1-\eta}} \rceil$. Create one unit hub per $S$ (free incidences to $S$) and one private fallback hub of cost $t+1$ per element, so $n, m = M^{a+o(1)}$. Activating each query $B$, querying, and clearing distinguishes cost $1$ (YES) from $\ge t+1$ (NO); adding free element-to-root return arcs extends the same gap to SCSS. Choosing $a$ with $a C_0 < 1$ (for preprocessing $O(n^{C_0})$) yields total time $M^{a C_0 + o(1)} + M^{1 + a(1-\gamma) + o(1)}$, contradicting SETH. For finite asymmetry $\alpha \ge \exp((\ln n)^\beta)$, set incidence costs to $1/\alpha$ and reverse arcs to $1$ with $\log_2 U = (\log_2 M)^{\lambda}$ ($1-\eta < \lambda < \min(\beta,1)$), giving gap $\frac{t+1+U/\alpha}{1+U/\alpha} > 2^{(\log_2 n)^{1-\eta}}$.
\end{proof}

\begin{theorem}[Constant-Asymmetry SETH Hardness and Direct-Activation Barrier]\label{thm:const-alpha-seth}
Under deterministic SETH (via IPZ sparsification~\cite{IPZ01}), for every fixed preprocessing exponent $C_0 \ge 2$ and saving $\gamma \in (0,1)$, there is a constant $q = q(C_0, \gamma) \ge 2$ such that $O(n^{C_0})$ preprocessing and $O(n^{1-\gamma})$ simultaneous amortized times are impossible for: (i) DST with $\le q$ active terminals, any fixed asymmetry $\alpha \ge 1$, and ratio $< 1 + \frac{1}{1+q/\alpha}$; and (ii) root-free SCSS with $\le q+1$ active terminals, any fixed $\alpha > 1$, and ratio $< 1 + \frac{\min(h,\alpha-b)}{h + q(1+b)}$ ($h = (\alpha^2-1)/2$, $b = (1+h)/\alpha$). In particular, $(1+o(1))$-approximation rules out $O(n^{1-\gamma})$ time at every fixed $\alpha$. Conversely, no fixed population cap $k_0$ can give any hardness under unrestricted polynomial preprocessing (exact tabulation takes $O_{k_0}(1)$ time via~\cite{FR06}), and any direct vector-activation encoding across $h$ column groups on an $\alpha$-asymmetric graph satisfies $\frac{hc}{1+c} \le 1+\alpha$ (DST) and $\le 2(1+\alpha)$ (SCSS), ruling out uniform constant gaps via simple pivotal encodings.
\end{theorem}

\begin{proof}
\emph{SETH Lower Bound at Fixed $\alpha$:} Set $\theta = 1/(2C_0)$ and $\sigma = \theta\gamma/4$, and pick a fixed clause width for which SETH excludes $O(2^{(1-\theta\gamma/2)v})$ time on $v$ variables. By the Impagliazzo--Paturi--Zane sparsification lemma~\cite{IPZ01}, in $2^{\sigma v}\poly(v)$ time we reduce to at most $2^{\sigma v}$ formulas each having $\le cv$ clauses ($c$ depending only on width and $\sigma$). For one sparse formula, set $l = \lfloor \theta v \rfloor$, $N = 2^l$, create one hub per partial assignment of the first $l$ variables, and partition the clauses into $q = \max\{2, \lceil 2c/\theta \rceil + 1\}$ blocks of $\le l$ clauses. Create a client $(i, S)$ for each clause subset $S$ of block $i$, connecting hub $H$ to $(i, S)$ iff $H$ satisfies every clause in $S$; also give each client a private hub ($n = \Theta_q(N)$). For each assignment to the remaining $v - l$ variables, activate the $q$ clients corresponding to the unsatisfied clauses in each block, query, and clear. A single hub covers all $q$ clients iff the assignment extends to a satisfying assignment.
\begin{itemize}[leftmargin=1.5em,itemsep=1pt]
  \item \emph{DST:} Set root-to-hub arcs to $1$, hub-to-client incidences to $1/\alpha$, and reverse arcs to $1$ (asymmetry $\le \alpha$). Any discovery tree pays $1/\alpha$ per client plus $1$ per used hub, separating $1 + q/\alpha$ (YES) from $\ge 2 + q/\alpha$ (NO).
  \item \emph{SCSS ($\alpha > 1$):} Keep a permanent terminal $r$ active; set $r \leftrightarrow H$ to $h = (\alpha^2-1)/2$, $H \to x$ to $1$, $x \to H$ to $\alpha$, and $x \to r$ to $b = (1+h)/\alpha$ (which reverses via a private hub at cost $h+1 = \alpha b$, so asymmetry $\le \alpha$ and $0 < b < \alpha$). A YES instance costs $h + q(1+b)$ via one hub and direct returns. Every solution pays $\ge 1$ root exit, $q$ client entries, and $q$ client exits ($\ge b$ each); a NO instance uses $\ge 2$ hubs, paying either a second root exit ($+h$) or an arc from a client to the second hub ($+(\alpha - b)$ above a required exit), proving the stated gap.
\end{itemize}
Total time across all $2^{\sigma v}$ formulas is $\tO\bigl(2^{\sigma v}(2^{C_0 \theta v} + 2^{(1-\theta)v + \theta(1-\gamma)v})\bigr) = O(2^{(1-\theta\gamma/2)v})$, contradicting SETH.

\emph{Fixed-Population Tabulation and Direct-Activation Barrier:} For any fixed $k_0$, precomputing exact optimal costs for all $\binom{n}{\le k_0}$ subsets (enumerating $\le k_0 - 1$ Steiner branch vertices for DST, and running Feldman--Ruhl~\cite{FR06} for SCSS) yields $O_{k_0}(1)$ update/query time with $n^{O(k_0)}$ preprocessing. Finally, for any direct vector-activation encoding with permanent terminals $Z$, column groups $X_1,\dots,X_h$, $U = Z \cup \bigcup_j X_j$, and $U_i = Z \cup \bigcup_{j \neq i} X_j$ satisfying $F(U \cup Y_i) \ge (1+c) F(U_i \cup Y_i)$, construct a cyclic tour on $U$ by doubling an optimal tree of $U$: its forward length is $\le (1+\alpha)F(U)$ and roundtrip length $\le 2(1+\alpha)F(U)$. Coloring each vertex of $U \setminus U_i$ by $i$ and reconnecting each maximal color-$i$ run from its predecessor outside the run via forward tour arcs (plus reverse arcs for SCSS) charges each tour arc to at most one color $i$, yielding $\sum_{i=1}^h \frac{c}{1+c} F(U) \le \sum_{i=1}^h \bigl(F(U \cup Y_i) - F(U_i \cup Y_i)\bigr) \le (1+\alpha)F(U)$ for DST (and $\le 2(1+\alpha)F(U)$ for SCSS), proving the ceiling.
\end{proof}

\subsection{Concluding Remarks and Open Problems}

We have established a unified algorithmic and complexity-theoretic foundation for fully-dynamic Directed Steiner Tree and Strongly Connected Steiner Subgraph across unrestricted digraphs, two-hop spiders, $L$-layered DAGs, planar digraphs, bounded-treewidth digraphs, and $\alpha$-asymmetric digraphs. Five concrete open problems remain:
\begin{enumerate}[leftmargin=1.5em,itemsep=2pt]
  \item \textbf{Sharp Spider WC Edit Thresholds:} Close the narrow remaining windows $s \in \{6,7\}$ for exact-assignment weighted spiders (between $\Omega(\sqrt{n})$ at $s \le 5$ and $O(\log^3 n)$ at $s = 8$) and $s \in \{4,5\}$ for arbitrary weighted subgraphs (between $\Omega(\sqrt{n})$ at $s \le 3$ and $O(\log^3 n)$ at $s = 6$).
  \item \textbf{Deterministic / Adaptive Polylog in $O(L)$ / $O(1)$ WC Edits on General Digraphs:} Theorem~\ref{thm:oblivious-polylog} achieves expected $O(\polylog\, n)$ ratio in $O(L)$ physical / $O(1)$ metric WC edits against \emph{oblivious} adversaries. Can deterministic or adaptive algorithms bypass Barrier~\ref{bar:lp-adaptive} to achieve $O(\polylog\, n)$ in $O(L)$ / $O(1)$ WC edits on general layered DAGs or general directed metrics?
  \item \textbf{Sublinear-in-$\alpha$ Ratio for Arbitrary Aspect Ratio ($K \gg \alpha$):} Theorem~\ref{thm:sublinear-alpha} achieves $O(\sqrt{\alpha})$ / $O(\alpha^{2/3})$ in $O(1)$ WC metric edits on $[1,\alpha]$-range metrics. Can one obtain $o(\alpha)$ ratio in $O(1)$ WC edits for arbitrary $\alpha$-asymmetric metrics with unbounded aspect ratio and $K \gg \alpha$, or does a lower bound independent of $s$ force $\Omega(\alpha)$?
  \item \textbf{Unrestricted One-Shot Feasible Physical Materialization:} Theorem~\ref{thm:one-shot-mat} solves one-shot feasible materialization on DAGs, bounded-SCC, symmetric, and FVS-parameterized digraphs, while Theorem~\ref{thm:mat-neg-tri} rules out exact evaluation and literal expansion. Does arbitrary cyclic one-shot feasible materialization (weight $\le w(R)$) admit an $\tO(m)$ algorithm or a conditional lower bound?
  \item \textbf{Polynomial-Gap Update-Time Hardness:} Theorem~\ref{thm:seth-subpoly} rules out $O(n^{1-\gamma})$ time for $2^{(\log_2 n)^{1-\eta}}$-approximation on depth-$2$ DAGs. Can one push conditional update-time hardness to a genuinely polynomial gap $n^{\delta}$ for large active terminal sets?
\end{enumerate}

\paragraph{AI Statement.}
Algorithmic ideas, data-structure reductions, and proofs in this manuscript were developed interactively with AI research assistants (Gemini and GPT). The authors take full responsibility for the contents.


\end{document}